\documentclass[reprint,amsmath,amssymb,aps,prl,superscriptaddress,nofootinbib]{revtex4-2}
\usepackage{graphicx}
\usepackage{amsmath,amssymb,amsfonts,mathtools}
\usepackage[table]{xcolor}
\usepackage{tikz}
\usetikzlibrary{arrows.meta,decorations.pathreplacing,calc,fit,backgrounds,shapes.misc,shapes.geometric}
\usetikzlibrary{decorations.pathreplacing}
\usetikzlibrary{decorations.pathmorphing}
\usetikzlibrary{circuits.logic.US,circuits.logic.IEC,fit}
\usepackage[colorlinks=true,citecolor=teal,linkcolor=teal,urlcolor=teal]{hyperref}
\usepackage{cleveref}
\hypersetup{pdftitle={A logical Hadamard gate for semi-self-dual tile codes},pdfauthor={Vincent Steffan, Shin Ho Choe, Jens Niklas Eberhardt}}
\crefname{appendix}{Appendix}{Appendices}
\Crefname{appendix}{Appendix}{Appendices}

\usepackage{ragged2e}
\makeatletter
\long\def\@makecaption#1#2{%
 \vskip\abovecaptionskip
 {\justifying\noindent #1.\ #2\par}%
 \vskip\belowcaptionskip
}
\makeatother

\definecolor{Xc}{RGB}{212,17,89}%
\definecolor{Zc}{RGB}{26,133,255}%
\definecolor{Gc}{RGB}{60,160,90}
\definecolor{Oc}{RGB}{235,150,40}

\definecolor{good_red}{RGB}{212, 17, 89}
\definecolor{good_blue}{RGB}{26, 133, 255}

\newcommand{\latticecolor}{gray}
\newcommand{\latticethickness}{thick}
\newcommand{\supportthickness}{2pt}

\tikzset{
  xcol/.style     = {Xc},
  zcol/.style     = {Zc},
  latt/.style     = {gray!55, line width=0.3pt},
  dq/.style       = {circle, fill=black, draw=none, inner sep=0pt, minimum size=1.8pt},
  chk/.style      = {rectangle, draw, inner sep=0pt, minimum size=3.3pt, line width=0.45pt},
  bulkchk/.style  = {fill},
  bndchk/.style   = {fill=white},
  tile/.style     = {line width=1.7pt, opacity=0.8, line cap=round},
  tiledash/.style = {line width=1.7pt, opacity=0.95, line cap=round,
                     dash pattern=on 1.6pt off 1.9pt},
  shiftarw/.style = {-{Stealth[length=1.2mm]}, black!55, line width=0.35pt},
  strg/.style     = {line width=1.4pt, opacity=0.5, line cap=round, line join=round},
  lgl/.style      = {circle, draw, line width=0.55pt, inner sep=0pt,
                     minimum size=5pt, fill, fill opacity=0.22},
  anc/.style      = {circle, draw=black!70, fill=white, line width=0.45pt,
                     inner sep=0pt, minimum size=3.2pt},
  mzq/.style      = {cross out, draw=Zc, line width=0.7pt, inner sep=0pt, minimum size=3.4pt},
  mxq/.style      = {cross out, draw=Xc, line width=0.7pt, inner sep=0pt, minimum size=3.4pt},
  trg/.style      = {cross out, draw=black!30, line width=0.4pt, inner sep=0pt, minimum size=2.4pt},
  bar/.style      = {line width=1.8pt, line cap=round},
  ghost/.style    = {gray!60, densely dashed, line width=0.5pt},
  ribbon/.style   = {line width=2.4pt, opacity=0.45, line cap=round, line join=round},
  arw/.style      = {-{Stealth[length=2mm]}, black!70, line width=0.7pt},
  tileghost/.style= {line width=1.7pt, black!22, line cap=round},
  qdot/.style     = {circle, draw=white, fill, line width=0.35pt,
                     inner sep=0pt, minimum size=3.4pt},
  hop1/.style     = {-{Stealth[length=1.5mm]}, Gc, line width=0.9pt},
  hop2/.style     = {-{Stealth[length=1.5mm]}, Oc!85!black, line width=0.9pt},
  hexc/.style     = {fill=Xc!5, draw=black!30, line width=0.4pt},
  qbig/.style     = {circle, draw=Zc!70!black, fill=Zc!35, line width=0.45pt,
                     inner sep=0pt, minimum size=5.4pt},
  tcoup/.style    = {rounded rectangle, draw=Gc!80!black, fill=Gc!30,
                     line width=0.4pt, inner sep=0pt,
                     minimum height=3.4pt, minimum width=6pt, rotate=0},
  cel/.style      = {diamond, draw=Oc!80!black, fill=Oc!35, line width=0.4pt,
                     inner sep=0pt, minimum size=4.4pt},
}
\newcommand{\code}[1]{[\![#1]\!]}
\newcommand{\opX}{\mathrm{X}}
\newcommand{\opZ}{\mathrm{Z}}

\begin{document}

\title{A logical Hadamard gate for semi-self-dual tile codes}

\author{Vincent Steffan$^\S$}
\email[]{vincent.steffan@iqm.tech}
\affiliation{IQM Quantum Computers, Georg-Brauchle-Ring 23-25, 80992 Munich, Germany}

\author{Shin Ho Choe$^\S$}
\email[]{shinho.choe@iqm.tech}
\affiliation{IQM Quantum Computers, Georg-Brauchle-Ring 23-25, 80992 Munich, Germany}

\author{Jens Niklas Eberhardt}
\email[]{mail@jenseberhardt.com}
\affiliation{Institute of Mathematics, Johannes Gutenberg-Universit\"at Mainz, 55128 Mainz, Germany}

\date{\today}

\begin{abstract}
Tile codes are quantum low-density parity-check (qLDPC) codes that are local on a 2D lattice with open boundary conditions. Several families of tile codes, like barbell codes, directional tile codes, and vine codes, can be implemented on realistic near-term hardware; directional tile codes and vine codes can even be realized on a 2D nearest-neighbor architecture. These families of tile codes have been shown to work well as memories in circuit-level noise simulations, and protocols exist for measuring products of purely $X$- or purely $Z$-type Pauli operators and for performing logical CNOT gates. Other logical gates for tile codes, however, remain unclear to date. In this letter, we introduce \textit{semi-self-dual} tile codes, in which the $X$- and $Z$-tiles are identical up to a shift, and present a general protocol for implementing a low-overhead, fault-tolerant Hadamard gate on any semi-self-dual tile code. Since all directional tile codes and an instance of the barbell codes are semi-self-dual, this solves the problem of introducing a logical Hadamard gate for tile codes for realistic hardware. We confirm in circuit-level simulations that, below a break-even physical error rate, our protocol outperforms a physical Hadamard gate even at low code distances.

\end{abstract}

\maketitle
{\let\thefootnote\relax\footnotetext{$^{\S}$These authors contributed equally to this work.}}

\usetikzlibrary{arrows.meta}
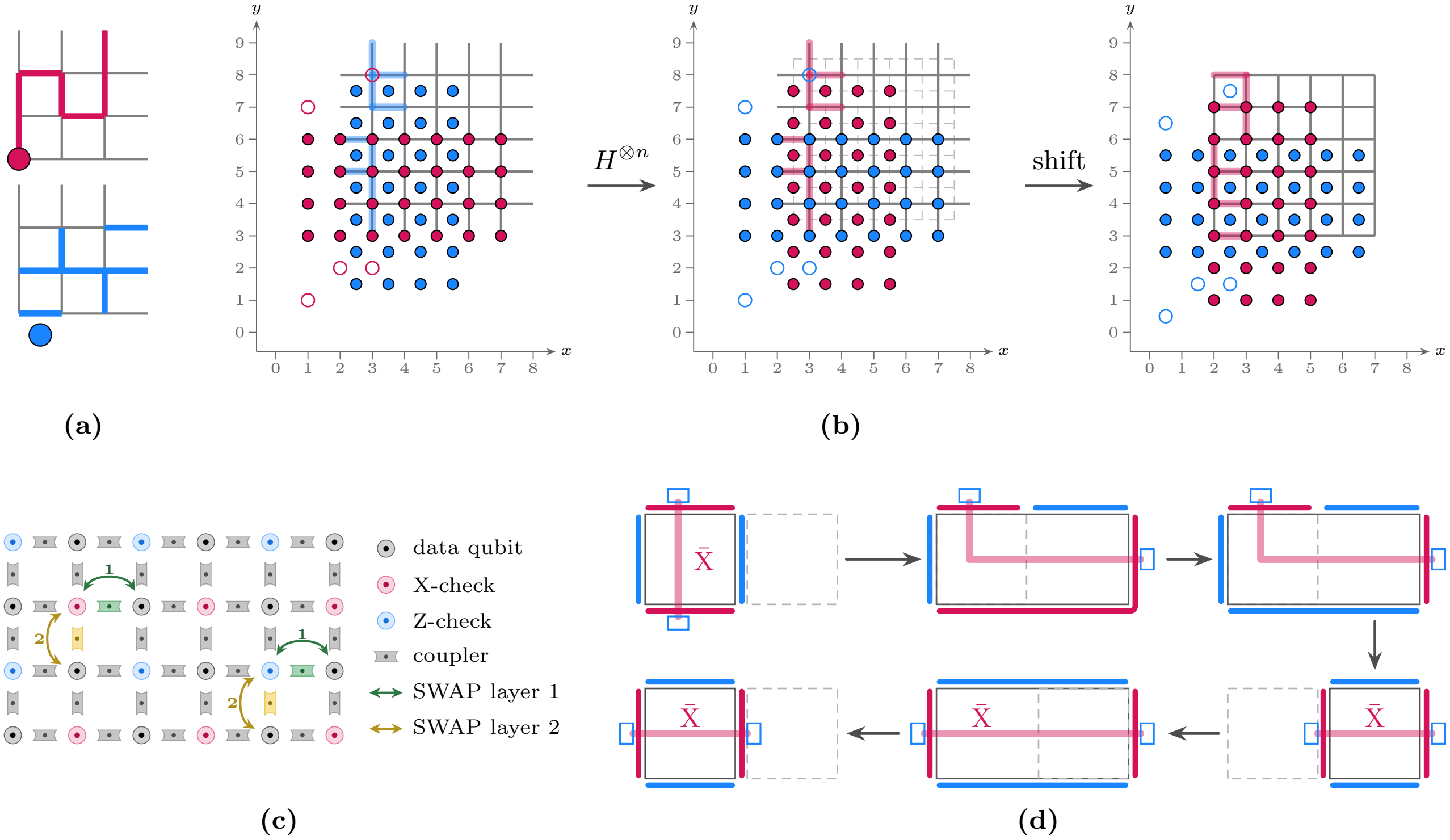
\begin{figure*}[t]
\centering
\definecolor{good_red}{RGB}{212,17,89}
\definecolor{good_blue}{RGB}{26,133,255}
\definecolor{swap_green}{RGB}{60,160,90}
\definecolor{swap_yellow}{RGB}{240,195,40}
\providecommand{\latticecolor}{gray}
\providecommand{\latticethickness}{thick}
\providecommand{\supportthickness}{2pt}
\providecommand{\opX}{\mathrm{X}}
\providecommand{\opZ}{\mathrm{Z}}
\providecommand{\code}[1]{[\![#1]\!]}
\begin{tikzpicture}[
  lbl/.style    = {font=\small\bfseries, anchor=north},%
  dlatt/.style  = {gray!55, line width=0.35pt, densely dashed},%
  bar/.style    = {line width=1.8pt, line cap=round},%
  ghost/.style  = {gray!60, densely dashed, line width=0.5pt},%
  ribbon/.style = {line width=2.4pt, opacity=0.45, line cap=round, line join=round},
  cond/.style   = {line width=0.6pt},%
  arw/.style    = {-{Stealth[length=2mm]}, black!70, line width=0.7pt},
  axl/.style    = {black!60, line width=0.35pt, -{Stealth[length=1.1mm]}},
  axt/.style    = {black!60, line width=0.35pt},
  flow/.style   = {-{Stealth[length=2.2mm]}, black!70, line width=0.9pt,
                   line cap=round, line join=round},%
  swapone/.style= {draw=swap_green!70!black,  fill=swap_green,  fill opacity=0.30,
                   line width=0.7pt},%
  swaptwo/.style= {draw=swap_yellow!70!black, fill=swap_yellow, fill opacity=0.40,
                   line width=0.7pt},%
]

\begin{scope}[shift={(0.37,2.95)},scale=0.50]
    \foreach \x in {0,1,2} {
        \draw[\latticecolor, \latticethickness] (\x,0) -- (\x,3);
    }
    \foreach \y in {0,1,2} {
        \draw[\latticecolor, \latticethickness] (0,\y) -- (3,\y);
    }
    \foreach \p in {{(0,2)},{(1,1)}} {
        \draw[good_red, line width=\supportthickness] \p -- ++(1,0);
    }
    \foreach \p in {{(0,0)},{(0,1)},{(1,1)},{(2,1)},{(2,2)}} {
        \draw[good_red, line width=\supportthickness] \p -- ++(0,1);
    }
    \draw[fill=good_red, line width=0.4pt] (0,0) circle (0.26);

\end{scope}

\begin{scope}[shift={(0.37,1.15)},scale=0.50]
    \foreach \x in {0,1,2} {
        \draw[\latticecolor, \latticethickness] (\x,0) -- (\x,3);
    }
    \foreach \y in {0,1,2} {
        \draw[\latticecolor, \latticethickness] (0,\y) -- (3,\y);
    }
    \foreach \p in {{(0,0)},{(0,1)},{(1,1)},{(2,1)},{(2,2)}} {
        \draw[good_blue, line width=\supportthickness] \p -- ++(1,0);
    }
    \foreach \p in {{(1,1)},{(2,0)}} {
        \draw[good_blue, line width=\supportthickness] \p -- ++(0,1);
    }
    \draw[fill=good_blue, line width=0.4pt] (0.5,-0.5) circle (0.26);
\end{scope}
\node[lbl] at (1.12,0.10) {(a)};

\begin{scope}[shift={(3.365,0.93)}, scale=0.75]
    \begin{scope}[shift={(0.25,0.75)}]
        \foreach \x in {0,...,4} {
            \draw[\latticecolor, \latticethickness] (\x/2 + 1.25,.75) -- (\x/2 + 1.25,3.75);
        }
        \foreach \y in {0,...,4} {
            \draw[\latticecolor, \latticethickness] (0.75,\y/2 + 1.25) -- (3.75,\y/2 + 1.25);
        }
        \draw[ribbon,good_blue] (1.25,.75) -- (1.25,2.25);
        \draw[ribbon,good_blue] (1.25,3.75) -- (1.25,2.75);
        \draw[ribbon,good_blue] (.75,1.75) -- (1.25,1.75);
        \draw[ribbon,good_blue] (.75,2.25) -- (1.25,2.25);
        \draw[ribbon,good_blue] (1.25,2.75) -- (1.75,2.75);
        \draw[ribbon,good_blue] (1.25,3.25) -- (1.75,3.25);
        \foreach \x in {2,...,5} {
            \foreach \y in {2,...,5} {
                \draw[fill=good_red] (\x/2 + .25,\y/2 - .25) circle (0.085);
            }
        }
        \foreach \x in {2,...,5} {
            \foreach \y in {2,...,5} {
                \draw[fill=good_blue] (\x/2,\y/2) circle (0.085);
            }
        }
        \foreach \x in {2,...,5} {
            \draw[fill=good_blue] (\x/2,0.5) circle (0.085);
            \draw[fill=good_blue] (\x/2,0)   circle (0.085);
            \draw[fill=good_blue] (\x/2,3)   circle (0.085);
        }
        \foreach \y in {2,...,5} {
            \draw[fill=good_red] (0.75,\y/2 - .25) circle (0.085);
            \draw[fill=good_red] (0.25,\y/2 - .25) circle (0.085);
            \draw[fill=good_red] (3.25,\y/2 - .25) circle (0.085);
        }
        \foreach \p in {{(0.75,0.25)},{(1.25,0.25)},{(.25,-0.25)},{(0.25,2.75)},{(1.25,3.25)}} {
            \draw[good_red, line width=0.5pt] \p circle (0.1);
        }
    \end{scope}
    \draw[axl] (-0.30,-0.30) -- (4.35,-0.30);
    \draw[axl] (-0.30,-0.30) -- (-0.30,4.85);
    \foreach \n in {0,...,8} {
        \draw[axt] (\n/2,-0.30) -- (\n/2,-0.42) node[below,font=\tiny,inner sep=1.1pt] {$\n$};
    }
    \foreach \n in {0,...,9} {
        \draw[axt] (-0.30,\n/2) -- (-0.42,\n/2) node[left,font=\tiny,inner sep=1.1pt] {$\n$};
    }
    \node[font=\tiny] at (4.52,-0.30) {$x$};
    \node[font=\tiny] at (-0.30,5.02) {$y$};
\end{scope}

\draw[arw] (7.00,2.64) -- (7.80,2.64);
\node[anchor=south,font=\small] at (7.40,2.72) {$H^{\otimes n}$};

\begin{scope}[shift={(8.46,0.93)}, scale=0.75]
    \begin{scope}[shift={(0.25,0.75)}]
        \foreach \x in {2,...,7} {
            \draw[dlatt] (\x/2,1) -- (\x/2,3.5);
        }
        \foreach \y in {2,...,7} {
            \draw[dlatt] (1,\y/2) -- (3.5,\y/2);
        }
    \end{scope}
    \begin{scope}[shift={(0.25,0.75)}]
        \foreach \x in {0,...,4} {
            \draw[\latticecolor, \latticethickness] (\x/2 + 1.25,.75) -- (\x/2 + 1.25,3.75);
        }
        \foreach \y in {0,...,4} {
            \draw[\latticecolor, \latticethickness] (0.75,\y/2 + 1.25) -- (3.75,\y/2 + 1.25);
        }
        \draw[ribbon,good_red] (1.25,.75) -- (1.25,2.25);
        \draw[ribbon,good_red] (1.25,3.75) -- (1.25,2.75);
        \draw[ribbon,good_red] (.75,1.75) -- (1.25,1.75);
        \draw[ribbon,good_red] (.75,2.25) -- (1.25,2.25);
        \draw[ribbon,good_red] (1.25,2.75) -- (1.75,2.75);
        \draw[ribbon,good_red] (1.25,3.25) -- (1.75,3.25);
        \foreach \x in {2,...,5} {
            \foreach \y in {2,...,5} {
                \draw[fill=good_blue] (\x/2 + .25,\y/2 - .25) circle (0.085);
            }
        }
        \foreach \x in {2,...,5} {
            \foreach \y in {2,...,5} {
                \draw[fill=good_red] (\x/2,\y/2) circle (0.085);
            }
        }
        \foreach \x in {2,...,5} {
            \draw[fill=good_red] (\x/2,0.5) circle (0.085);
            \draw[fill=good_red] (\x/2,0)   circle (0.085);
            \draw[fill=good_red] (\x/2,3)   circle (0.085);
        }
        \foreach \y in {2,...,5} {
            \draw[fill=good_blue] (0.75,\y/2 - .25) circle (0.085);
            \draw[fill=good_blue] (0.25,\y/2 - .25) circle (0.085);
            \draw[fill=good_blue] (3.25,\y/2 - .25) circle (0.085);
        }
        \foreach \p in {{(0.75,0.25)},{(1.25,0.25)},{(.25,-0.25)},{(0.25,2.75)},{(1.25,3.25)}} {
            \draw[good_blue, line width=0.5pt] \p circle (0.1);
        }
    \end{scope}
    \draw[axl] (-0.30,-0.30) -- (4.35,-0.30);
    \draw[axl] (-0.30,-0.30) -- (-0.30,4.85);
    \foreach \n in {0,...,8} {
        \draw[axt] (\n/2,-0.30) -- (\n/2,-0.42) node[below,font=\tiny,inner sep=1.1pt] {$\n$};
    }
    \foreach \n in {0,...,9} {
        \draw[axt] (-0.30,\n/2) -- (-0.42,\n/2) node[left,font=\tiny,inner sep=1.1pt] {$\n$};
    }
    \node[font=\tiny] at (4.52,-0.30) {$x$};
    \node[font=\tiny] at (-0.30,5.02) {$y$};
\end{scope}

\draw[arw] (12.10,2.64) -- (12.90,2.64);
\node[anchor=south,font=\small] at (12.50,2.72) {shift};

\begin{scope}[shift={(13.55,0.93)}, scale=0.75]
    \begin{scope}[shift={(0.00,0.50)}]
        \foreach \x in {2,...,7} {
            \draw[\latticecolor, \latticethickness] (\x/2,1) -- (\x/2,3.5);
        }
        \foreach \y in {2,...,7} {
            \draw[\latticecolor, \latticethickness] (1,\y/2) -- (3.5,\y/2);
        }
        \draw[ribbon,good_red] (1,1) -- (1.5,1);
        \draw[ribbon,good_red] (1,1.5) -- (1.5,1.5);
        \draw[ribbon,good_red] (1,2) -- (1.5,2);
        \draw[ribbon,good_red] (1,3.5) -- (1.5,3.5);
        \draw[ribbon,good_red] (1,3) -- (1.5,3);
        \draw[ribbon,good_red] (1,1.5) -- (1,2.5);
        \draw[ribbon,good_red] (1.5,2.5) -- (1.5,3.5);
        \foreach \x in {2,...,5} {
            \foreach \y in {2,...,5} {
                \draw[fill=good_blue] (\x/2 + .25,\y/2 - .25) circle (0.085);
            }
        }
        \foreach \x in {2,...,5} {
            \foreach \y in {2,...,5} {
                \draw[fill=good_red] (\x/2,\y/2) circle (0.085);
            }
        }
        \foreach \x in {2,...,5} {
            \draw[fill=good_red] (\x/2,0.5) circle (0.085);
            \draw[fill=good_red] (\x/2,0)   circle (0.085);
            \draw[fill=good_red] (\x/2,3)   circle (0.085);
        }
        \foreach \y in {2,...,5} {
            \draw[fill=good_blue] (0.75,\y/2 - .25) circle (0.085);
            \draw[fill=good_blue] (0.25,\y/2 - .25) circle (0.085);
            \draw[fill=good_blue] (3.25,\y/2 - .25) circle (0.085);
        }
        \foreach \p in {{(0.75,0.25)},{(1.25,0.25)},{(.25,-0.25)},{(0.25,2.75)},{(1.25,3.25)}} {
            \draw[good_blue, line width=0.5pt] \p circle (0.1);
        }
    \end{scope}
    \draw[axl] (-0.30,-0.30) -- (4.35,-0.30);
    \draw[axl] (-0.30,-0.30) -- (-0.30,4.85);
    \foreach \n in {0,...,8} {
        \draw[axt] (\n/2,-0.30) -- (\n/2,-0.42) node[below,font=\tiny,inner sep=1.1pt] {$\n$};
    }
    \foreach \n in {0,...,9} {
        \draw[axt] (-0.30,\n/2) -- (-0.42,\n/2) node[left,font=\tiny,inner sep=1.1pt] {$\n$};
    }
    \node[font=\tiny] at (4.52,-0.30) {$x$};
    \node[font=\tiny] at (-0.30,5.02) {$y$};
\end{scope}
\node[lbl] at (9.95,0.10) {(b)};

\begin{scope}[shift={(-0.45,-5.265)},scale=1.50,
  pics/qubit/.style={code={
    \draw[#1!60, fill=#1!18, line width=0.3pt] (0,0) circle (0.10);
    \fill[#1!85!black] (0,0) circle (0.032);
  }},
  pics/coupler/.style={code={
    \draw[#1!75, fill=#1!45, line width=0.3pt]
      (-0.135,-0.06) -- (0.135,-0.06) to[bend left=45] (0.135,0.06)
      -- (-0.135,0.06) to[bend left=45] cycle;
    \fill[#1!60!black] (0,0) circle (0.025);
  }},
  swaparr/.style={{Stealth[length=1.3mm,width=1.2mm]}-{Stealth[length=1.3mm,width=1.2mm]},
                  line width=0.75pt},
  swapnum/.style={font=\tiny\bfseries, inner sep=0.8pt},
]
    \foreach \x in {1,...,5} {
        \foreach \y in {2,...,5} {
            \pic at ({(\x+0.5)/2},{\y/2}) {coupler=gray};
        }
    }
    \foreach \x in {1,...,6} {
        \foreach \y in {2,...,4} {
            \pic[rotate=90] at ({\x/2},{(\y+0.5)/2}) {coupler=gray};
        }
    }
    \foreach \p in {{(1.25,2)},{(2.75,1.5)}} {
        \pic at \p {coupler=swap_green};
    }
    \foreach \p in {{(1,1.75)},{(2.5,1.25)}} {
        \pic[rotate=90] at \p {coupler=swap_yellow};
    }
    \foreach \x in {1,...,6} {
        \foreach \y in {2,...,5} {
            \pgfmathtruncatemacro{\px}{mod(\x,2)}
            \pgfmathtruncatemacro{\py}{mod(\y,2)}
            \ifnum\px=\py
                \ifnum\px=0 \def\qcol{good_red}\else\def\qcol{good_blue}\fi
            \else
                \def\qcol{black}
            \fi
            \pic at ({\x/2},{\y/2}) {qubit=\qcol};
        }
    }
    \draw[swaparr, swap_green!75!black] (1.05,2.12) to[bend left=60]
        node[swapnum, above, swap_green!60!black] {1} (1.45,2.12);
    \draw[swaparr, swap_yellow!75!black] (0.88,1.95) to[bend right=60]
        node[swapnum, left, swap_yellow!70!black] {2} (0.88,1.55);
    \draw[swaparr, swap_green!75!black] (2.55,1.62) to[bend left=60]
        node[swapnum, above, swap_green!60!black] {1} (2.95,1.62);
    \draw[swaparr, swap_yellow!75!black] (2.38,1.45) to[bend right=60]
        node[swapnum, left, swap_yellow!70!black] {2} (2.38,1.05);
    \begin{scope}[shift={(3.40,2.45)}, font=\scriptsize,
                  every node/.style={anchor=west, inner sep=1pt}]
        \pic at (0,0)     {qubit=black};      \node at (0.18,0)     {data qubit};
        \pic at (0,-0.28) {qubit=good_red};   \node at (0.18,-0.28) {$\opX$-check};
        \pic at (0,-0.56) {qubit=good_blue};  \node at (0.18,-0.56) {$\opZ$-check};
        \pic at (0,-0.84) {coupler=gray};     \node at (0.18,-0.84) {coupler};
        \draw[swaparr, swap_green!75!black]  (-0.13,-1.12) -- ++(0.26,0);
        \node at (0.18,-1.12) {SWAP layer 1};
        \draw[swaparr, swap_yellow!75!black] (-0.13,-1.40) -- ++(0.26,0);
        \node at (0.18,-1.40) {SWAP layer 2};
    \end{scope}
\end{scope}
\node[lbl] at (3.40,-4.50) {(c)};

\begin{scope}[shift={(7.67,-2.24)},scale=0.70]

\begin{scope}[shift={(0,0)}]
  \draw[black!70,line width=0.5pt] (0,0) rectangle ++(1.5,1.5);
  \draw[bar,good_blue] (-0.11,0.05) -- ++(0,1.4);
  \draw[bar,good_blue] (1.61,0.05) -- ++(0,1.4);
  \draw[bar,good_red]  (0.05,-0.11) -- ++(1.4,0);
  \draw[bar,good_red]  (0.05,1.61) -- ++(1.4,0);
  \draw[ribbon,good_red] (0.55,-0.20) -- (0.55,1.70);
  \draw[cond,good_blue] (0.38,-0.42) rectangle ++(0.34,0.22);
  \draw[cond,good_blue] (0.38,1.70)  rectangle ++(0.34,0.22);
  \node[good_red,font=\small] at (0.98,0.75) {$\bar\opX$};
  \draw[ghost] (1.70,0) rectangle ++(1.5,1.5);
\end{scope}

\begin{scope}[shift={(4.85,0)}]
  \draw[ghost] (0,0) rectangle ++(1.5,1.5);
  \draw[black!65,line width=0.5pt] (0,0) rectangle ++(3.2,1.5);
  \draw[bar,good_blue] (-0.11,0.05) -- ++(0,1.4);
  \draw[bar,good_red,rounded corners=1.6pt] (0.05,-0.11) -- (3.31,-0.11) -- (3.31,1.45);
  \draw[bar,good_red] (0.05,1.61) -- ++(1.30,0);
  \draw[bar,good_blue] (1.65,1.61) -- ++(1.50,0);
  \draw[ribbon,good_red] (0.55,1.70) -- (0.55,0.75) -- (3.40,0.75);
  \draw[cond,good_blue] (0.38,1.70) rectangle ++(0.34,0.22);
  \draw[cond,good_blue] (3.40,0.58) rectangle ++(0.22,0.34);
\end{scope}

\begin{scope}[shift={(9.70,0)}]
  \draw[ghost] (0,0) rectangle ++(1.5,1.5);
  \draw[black!65,line width=0.5pt] (0,0) rectangle ++(3.2,1.5);
  \draw[bar,good_blue] (-0.11,0.05) -- ++(0,1.4);
  \draw[bar,good_red] (3.31,0.05) -- ++(0,1.4);
  \draw[bar,good_blue] (0.05,-0.11) -- ++(3.10,0);
  \draw[bar,good_red] (0.05,1.61) -- ++(1.30,0);
  \draw[bar,good_blue] (1.65,1.61) -- ++(1.50,0);
  \draw[ribbon,good_red] (0.55,1.70) -- (0.55,0.75) -- (3.40,0.75);
  \draw[cond,good_blue] (0.38,1.70) rectangle ++(0.34,0.22);
  \draw[cond,good_blue] (3.40,0.58) rectangle ++(0.22,0.34);
\end{scope}

\begin{scope}[shift={(9.70,-2.90)}]
  \draw[ghost] (0,0) rectangle ++(1.5,1.5);
  \begin{scope}[shift={(1.70,0)}]
    \draw[black!70,line width=0.5pt] (0,0) rectangle ++(1.5,1.5);
    \draw[bar,good_red]  (-0.11,0.05) -- ++(0,1.4);
    \draw[bar,good_red]  (1.61,0.05) -- ++(0,1.4);
    \draw[bar,good_blue] (0.05,-0.11) -- ++(1.4,0);
    \draw[bar,good_blue] (0.05,1.61) -- ++(1.4,0);
    \draw[ribbon,good_red] (-0.20,0.75) -- (1.70,0.75);
    \draw[cond,good_blue] (-0.42,0.58) rectangle ++(0.22,0.34);
    \draw[cond,good_blue] (1.70,0.58)  rectangle ++(0.22,0.34);
    \node[good_red,font=\small] at (0.75,1.04) {$\bar\opX$};
  \end{scope}
\end{scope}

\begin{scope}[shift={(4.85,-2.90)}]
  \draw[black!65,line width=0.5pt] (0,0) rectangle ++(3.2,1.5);
  \draw[ghost] (1.70,0) rectangle ++(1.5,1.5);
  \draw[bar,good_red]  (-0.11,0.05) -- ++(0,1.4);
  \draw[bar,good_red]  (3.31,0.05) -- ++(0,1.4);
  \draw[bar,good_blue] (0.05,-0.11) -- ++(3.10,0);
  \draw[bar,good_blue] (0.05,1.61) -- ++(3.10,0);
  \draw[ribbon,good_red] (-0.20,0.75) -- (3.40,0.75);
  \draw[cond,good_blue] (-0.42,0.58) rectangle ++(0.22,0.34);
  \draw[cond,good_blue] (3.40,0.58)  rectangle ++(0.22,0.34);
  \node[good_red,font=\small] at (0.75,1.04) {$\bar\opX$};
\end{scope}

\begin{scope}[shift={(0,-2.90)}]
  \draw[ghost] (1.70,0) rectangle ++(1.5,1.5);
  \draw[black!70,line width=0.5pt] (0,0) rectangle ++(1.5,1.5);
  \draw[bar,good_red]  (-0.11,0.05) -- ++(0,1.4);
  \draw[bar,good_red]  (1.61,0.05) -- ++(0,1.4);
  \draw[bar,good_blue] (0.05,-0.11) -- ++(1.4,0);
  \draw[bar,good_blue] (0.05,1.61) -- ++(1.4,0);
  \draw[ribbon,good_red] (-0.20,0.75) -- (1.70,0.75);
  \draw[cond,good_blue] (-0.42,0.58) rectangle ++(0.22,0.34);
  \draw[cond,good_blue] (1.70,0.58)  rectangle ++(0.22,0.34);
  \node[good_red,font=\small] at (0.75,1.04) {$\bar\opX$};
\end{scope}

\draw[flow] (3.35,0.75)   -- (4.60,0.75);
\draw[flow] (8.70,0.75)   -- (9.45,0.75);
\draw[flow] (12.15,-0.28) -- (12.15,-1.10);
\draw[flow] (9.55,-2.15)  -- (8.70,-2.15);
\draw[flow] (4.22,-2.15)  -- (3.35,-2.15);
\end{scope}
\node[lbl] at (12.25,-4.50) {(d)};

\end{tikzpicture}
\caption{
In \textbf{(a)} we show a pair of semi-self-dual stabilizer tiles with their anchors. In \textbf{(b)}, we see a small instance of a tile code coming from these tiles. Stabilizer positions are specified by anchors; highlighted edges track a logical $Z$-operator; and open circles show the anyon that it moves between the top and bottom. Applying a transversal Hadamard gate on all physical qubits exchanges $X$- and $Z$-stabilizers and logical operators of the code. On the dual lattice (dashed lines in the background), this is another tile code derived from the same tiles, in which $X$- and $Z$-boundaries are exchanged. Shifting each physical qubit by applying the two transversal SWAP layers depicted in (c) brings the tile code back to the primal lattice. In \textbf{(c)}, we sketch how this shift can be achieved using two SWAP layers on a chip with nearest-neighbor connectivity. In the first step (green), data qubits exchange positions with the qubit to their left, and in the second step (yellow), with the check qubit below.
Finally, in \textbf{(d)}, we depict the fault-tolerant rotation of a tile code while visualizing how the logical $X$-operator, together with its excited anyons, deforms. At each step, the anyons associated with the logical operators are equivalent. Together with (b), this completely describes the logical action of the full Hadamard protocol.}
\label{fig:main}
\end{figure*}

Tile codes~\cite{steffan2025high,liang2025planarquantumlowdensityparitycheck} are among the most promising candidates for qLDPC codes on superconducting hardware. They are 2D-local codes that offer a drastic improvement in encoding efficiency over the surface code. Recently, several highly efficient subfamilies of tile codes such as \textit{barbell codes}, \textit{directional tile codes} and \textit{vine codes} have been presented that can be implemented on realistic superconducting chips~\cite{choe2026barbellcodesqldpccodes,gu2026nearestneighbourgatesneedhighrate,nixon2026vinecodeslowoverheadquantum,bae2026strictlylocaltilecodearchitectures}. For directional tile codes and vine codes, a nearest-neighbor square grid connectivity is sufficient to implement their syndrome extraction circuits using iSWAP gates.  Compared to the surface code, this saves up to an order of magnitude in qubit overhead without imposing any further requirements (such as additional layers or long-range connections) on the chip.

Logical memory experiments on real hardware with tile codes will therefore be possible in near-future devices with a few hundred qubits. What remains unclear so far is how to perform logical operations. First steps have been taken in~\cite{breuckmann2025logicaloperatorsderivedautomorphisms} and~\cite{yang2025planarfaulttolerantquantumcomputation}. In~\cite{breuckmann2025logicaloperatorsderivedautomorphisms}, so-called derived automorphisms that slide tile code patches are used to implement logical CNOT circuits. In~\cite{yang2025planarfaulttolerantquantumcomputation}, fault-tolerant measurements of purely $X$- or $Z$-type Pauli operators as
well as addressable logical CNOT gates are constructed. In~\cite{nixon2026vinecodeslowoverheadquantum}, it is mentioned that for self-dual vine codes, a Hadamard gate applied to all data qubits yields a logical Hadamard gate. All these operations need no connectivity beyond that of
the code itself. For other operations, such as the Clifford gates $H$ and $S$ or the injection of a magic state, the authors in~\cite{yang2025planarfaulttolerantquantumcomputation} resort to performing them on a surface code and swapping logical qubits between tile codes and the surface code using generic gadgets for lattice surgery on qLDPC codes. While in theory fault-tolerant and universal, this likely compromises most of the overhead savings of tile codes and imposes new, complicated, connectivity requirements on the chip.

In this letter, we show that it is indeed possible to \emph{natively} implement logical Hadamard  gates on a large family of tile codes, which we call \textit{semi-self-dual tile codes}. These codes have the property that their $X$- and $Z$-stabilizer generators are identical up to a fixed shift of the underlying lattice. The surface code, all directional tile codes in~\cite{gu2026nearestneighbourgatesneedhighrate}, and an instance of barbell codes~\cite{choe2026barbellcodesqldpccodes} are semi-self-dual. In this way, our protocol for Hadamard gates applies directly to the most efficient, hardware-realistic tile codes that are known.

This letter is structured as follows: We first provide an intuitive, high-level overview of anyons in 2D, which are useful for understanding the logical operators in tile codes. Then we recap the definition of tile codes and introduce semi-self-dual tile codes. Finally, we explain how to perform the logical Hadamard gates on this family of codes in a schematic, high-level fashion. We walk through a detailed, explicit example of a $\code{60,4,5}$ directional tile code in \Cref{app:worked}. We also demonstrate in circuit-level simulations compiled to gates native to superconducting hardware that our Hadamard gate outperforms the physical Hadamard gate for modest code sizes under realistic noise strength for both directional and barbell codes.

\textit{Anyons in 2D.---} To understand the logical action of our protocol, we use the language of commuting, translationally invariant Pauli Hamiltonians in 2D, see \cite{haah2016algebraic}.

Here, qubits sit on the edges of the square lattice $\mathbb Z^2$ and each vertex hosts $X$- and $Z$-stabilizers. These are translates of two Pauli operators supported in a $B \times B$ box, the \emph{$X$-tile} and the \emph{$Z$-tile}, for example,
\begin{equation}\label{eq: directional_stabilizer_tiles}
    \begin{tikzpicture}[scale=0.4]
        \def\horizontalqubits{(0,2),(1,1)}
        \def\verticalqubits{(0,0),(0,1),(1,1),(2,1),(2,2)}

        \def\horizontalqubitsz{(\boxsize - 1 - 0,\boxsize - 1 - 2),(\boxsize - 1 - 1,\boxsize - 1 - 2),(\boxsize - 1 - 2,\boxsize - 1 - 0)}
        \def\verticalqubitsz{(\boxsize - 1 - 0,\boxsize - 1 - 0),(\boxsize - 1 - 2,\boxsize - 1 - 1),(\boxsize - 1 - 2,\boxsize - 1 - 2)}
        \def\boxsize{3}

        \begin{scope}[xshift=0cm]
            \draw[\latticecolor, \latticethickness] (3,0) -- (0,0) -- (0,3) ;
            \draw[\latticecolor, \latticethickness] (1,0) -- (1,3);
            \draw[\latticecolor, \latticethickness] (2,0) -- (2,3);
            \draw[\latticecolor, \latticethickness] (0,1) -- (3,1);
            \draw[\latticecolor, \latticethickness] (0,2) -- (3,2);
            \fill[color = good_red, opacity = .0] (0,0) -- (3,0) -- (3,3) -- (0,3) -- cycle;
            \foreach \pos in \horizontalqubits {
                \draw[good_red, line width = \supportthickness] \pos -- ++(1,0);
            }
            \foreach \pos in \verticalqubits {
                \draw[good_red, line width = \supportthickness] \pos -- ++(0,1);
            }

            \draw[fill=good_red, color = good_red] (0,0) circle (0.15);
        \end{scope}

        \def\horizontalqubitsz{(2,2),(2,1),(1,1), (0,1),(0,0)}
        \def\verticalqubitsz{(2,0) ,(1,1)}
        \begin{scope}[xshift=5cm]
            \draw[\latticecolor, \latticethickness] (3,0) -- (0,0) -- (0,3) ;
            \draw[\latticecolor, \latticethickness] (1,0) -- (1,3);
            \draw[\latticecolor, \latticethickness] (2,0) -- (2,3);
            \draw[\latticecolor, \latticethickness] (0,1) -- (3,1);
            \draw[\latticecolor, \latticethickness] (0,2) -- (3,2);

            \foreach \pos in \horizontalqubitsz {
                \draw[good_blue, line width = \supportthickness] \pos -- ++(1,0);
            }
            \foreach \pos in \verticalqubitsz {
                \draw[good_blue, line width = \supportthickness] \pos -- ++(0,1);
            }

            \draw[fill=good_blue, color = good_blue] (0,0) circle (0.15);
        \end{scope}
    \end{tikzpicture}
\end{equation}
Choosing the $Z$-tile to be the $X$-tile rotated by $180^\circ$ with horizontal and vertical edges exchanged ensures that all stabilizers commute~\cite{haah2016algebraic}. By an additional algebraic \textit{topological order} condition, every finitely supported operator that commutes with all stabilizers is itself a stabilizer, see \cite{haah2016algebraic, breuckmann2025logicaloperatorsderivedautomorphisms}.
In this context, an \textit{anyon} is a collection of excited stabilizers. A Pauli operator $P$ creates the anyon $\epsilon(P)$ of stabilizers that anticommute with $P$. Two anyons $a_1$ and $a_2$ are \textit{equivalent} if $a_1 + a_2=\epsilon (P)$ for some Pauli operator $P$.

\textit{Tile codes.---}%
Tile codes are translationally
invariant codes with open boundary conditions that arise by cutting out a finite patch of this system, see \cite{steffan2025high,liang2025planarquantumlowdensityparitycheck}. For this, one chooses a lattice of bulk stabilizer positions, takes the union of all $B\times B$ boxes as physical qubits, and adds boundary stabilizers, for example $X$-stabilizers above and below and $Z$-stabilizers on the left and right, or the other way around. In some cases, one additionally removes unused qubits and stabilizers and adds additional corner stabilizers. For the stabilizer tiles above, the panels below show the bulk positions, the qubits with boundary stabilizers, and the final code.
\begin{equation*}\label{eq: everythingwithbulkandboundary}
    \begin{tikzpicture}[scale = .6, baseline=(current bounding box.center)]
    \begin{scope}

            \foreach \x in {0,...,3} {
                \foreach \y in {0,...,3} {
                    \draw[fill=black] (\x/2,\y/2) circle (0.1);
                }
            }

            \end{scope}
            \begin{scope}[xshift = 4.5cm]
            \foreach \x in {0,...,5} {
                \draw[\latticecolor, \latticethickness] (\x/2,0) -- (\x/2,3);
            }

            \foreach \y in {0,...,5} {
                \draw[\latticecolor, \latticethickness] (0,\y/2) -- (3,\y/2);
            }

            \foreach \x in {0,...,3} {
                \foreach \y in {0,...,3} {
                    \draw[fill=black] (\x/2,\y/2) circle (0.1);
                }
            }

            \foreach \x in {0,...,3} {
                \draw[fill=good_red, color = good_red] (\x/2,-0.5) circle (0.1);
                \draw[fill=good_red, color = good_red] (\x/2,-1) circle (0.1);
                \draw[fill=good_red, color = good_red] (\x/2,2) circle (0.1);
                \draw[fill=good_red, color = good_red] (\x/2,2.5) circle (0.1);
            }

            \foreach \y in {0,...,3} {
                \draw[fill=good_blue, color = good_blue] (-0.5,\y/2) circle (0.1);
                \draw[fill=good_blue, color = good_blue] (-1,\y/2) circle (0.1);
                \draw[fill=good_blue, color = good_blue] (2,\y/2) circle (0.1);
                \draw[fill=good_blue, color = good_blue] (2.5,\y/2) circle (0.1);
            }
            \end{scope}
        \begin{scope}[xshift = 10cm]
            \foreach \x in {0,...,5} {
                \draw[\latticecolor, \latticethickness] (\x/2,0) -- (\x/2,2.5);
            }

            \foreach \y in {0,...,5} {
                \draw[\latticecolor, \latticethickness] (0,\y/2) -- (2.5,\y/2);
            }

            \foreach \x in {0,...,3} {
                \foreach \y in {0,...,3} {
                    \draw[fill=black] (\x/2,\y/2) circle (0.1);
                }
            }

            \foreach \x in {0,...,3} {
                \draw[fill=good_red, color = good_red] (\x/2,-0.5) circle (0.1);
                \draw[fill=good_red, color = good_red] (\x/2,-1) circle (0.1);
                \draw[fill=good_red, color = good_red] (\x/2,2) circle (0.1);
            }

            \foreach \y in {0,...,3} {
                \draw[fill=good_blue, color = good_blue] (-0.5,\y/2) circle (0.1);
                \draw[fill=good_blue, color = good_blue] (-1,\y/2) circle (0.1);
                \draw[fill=good_blue, color = good_blue] (2,\y/2) circle (0.1);
            }
            \end{scope}
\end{tikzpicture}
\end{equation*}

We will use the following \emph{macroscopic} pictures to depict the boundaries, logical operators, and corresponding anyons in tile codes.

\begin{equation*}
    \begin{tikzpicture}
        \draw[] (0,0) rectangle (1.5,1.5);
        \draw[color = good_red, line width = .09cm, rounded corners] (0,-.2) -- (1.5,-.2);
        \draw[color = good_red, line width = .09cm, rounded corners] (0,1.7) -- (1.5,1.7);
        \draw[color = good_blue, line width = .09cm, rounded corners] (-.2,0) -- (-.2,1.5);
        \draw[color = good_blue, line width = .09cm, rounded corners] (1.7,0) -- (1.7,1.5);
        \draw[color = good_red, line width = .11cm, opacity = .5] (.2,-.1) -- (.2,1.6);
        \node[color = good_red, scale = .8] at (.5,1.2) {$\bar{X}$};
        \draw[color = good_blue] (-.15,-.35) rectangle (.55,-.05);
        \draw[color = good_blue] (-.15,1.55) rectangle (.55,1.85);
        \begin{scope}[xshift = 3cm]
            \draw[] (0,0) rectangle (1.5,1.5);
        \draw[color = good_red, line width = .09cm, rounded corners] (0,-.2) -- (1.5,-.2);
        \draw[color = good_red, line width = .09cm, rounded corners] (0,1.7) -- (1.5,1.7);
        \draw[color = good_blue, line width = .09cm, rounded corners] (-.2,0) -- (-.2,1.5);
        \draw[color = good_blue, line width = .09cm, rounded corners] (1.7,0) -- (1.7,1.5);
        \draw[color = good_blue, line width = .11cm, opacity = .5] (-.1,.2) -- (1.6,.2);
        \node[color = good_blue, scale = .8] at (1.2,.5) {$\bar{Z}$};

        \draw[color = good_red] (-.35,-.15) rectangle (-.05,.55);
        \draw[color = good_red] (1.55,-.15) rectangle (1.85,.55);
        \end{scope}
    \end{tikzpicture}
\end{equation*}
By \cite{breuckmann2025logicaloperatorsderivedautomorphisms}, every logical $X$-operator is equivalent to a vertical string-like operator of width $B-1$ that condenses in the $X$-boundaries. Embedded into the infinite lattice, it excites $Z$-type stabilizers in two $2(B-1)\times (B-1)$ boxes at the bottom and top, as depicted above. The anyons in the two boxes are equivalent, as witnessed by the logical $X$-operator. Mapping the logical operator to its anyon in the bottom box gives a bijection of (equivalence classes of) logical $X$-operators and $Z$-type anyons. An analogous picture holds for logical $Z$-operators.

\textit{Semi-self-dual tile codes.---}%
We call a tile code \textit{semi-self-dual} with offset $\delta\in (\frac{1}{2}\mathbb{Z})^2$ if the $X$- and $Z$-tiles are equal up to translating the $X$-tile by $\delta$.
The tile code presented in \Cref{eq: directional_stabilizer_tiles} as well as the surface code are semi-self-dual for $\delta = (\frac{1}{2},-\frac{1}{2})$ and $\delta = (-\frac{1}{2},-\frac{1}{2})$, respectively, as indicated by the arrows.
\begin{equation*}
    \begin{tikzpicture}[scale=0.4]
        \begin{scope}[xshift=0cm]
            \draw[\latticecolor, \latticethickness] (3,0) -- (0,0) -- (0,3);
            \draw[\latticecolor, \latticethickness] (1,0) -- (1,3);
            \draw[\latticecolor, \latticethickness] (2,0) -- (2,3);
            \draw[\latticecolor, \latticethickness] (0,1) -- (3,1);
            \draw[\latticecolor, \latticethickness] (0,2) -- (3,2);
            \foreach \pos in {(0,2),(1,1)}
                {\draw[good_red, line width = \supportthickness] \pos -- ++(1,0);}
            \foreach \pos in {(0,0),(0,1),(1,1),(2,1),(2,2)}
                {\draw[good_red, line width = \supportthickness] \pos -- ++(0,1);}
            \draw[fill=good_red, color = good_red] (0,0) circle (0.15);
            \foreach \ax/\ay in {0.5/2, 1.5/1, 0/0.5, 0/1.5, 1/1.5, 2/1.5, 2/2.5}
                {\draw[shiftarw] (\ax+0.12,\ay-0.12) -- (\ax+0.42,\ay-0.42);}
        \end{scope}
        \begin{scope}[xshift=5cm]
            \draw[\latticecolor, \latticethickness] (3,0) -- (0,0) -- (0,3);
            \draw[\latticecolor, \latticethickness] (1,0) -- (1,3);
            \draw[\latticecolor, \latticethickness] (2,0) -- (2,3);
            \draw[\latticecolor, \latticethickness] (0,1) -- (3,1);
            \draw[\latticecolor, \latticethickness] (0,2) -- (3,2);
            \foreach \pos in {(2,2),(2,1),(1,1),(0,1),(0,0)}
                {\draw[good_blue, line width = \supportthickness] \pos -- ++(1,0);}
            \foreach \pos in {(2,0),(1,1)}
                {\draw[good_blue, line width = \supportthickness] \pos -- ++(0,1);}
            \draw[fill=good_blue, color = good_blue] (0,0) circle (0.15);
        \end{scope}
        \begin{scope}[xshift=12cm]
            \draw[\latticecolor, \latticethickness] (0,2) -- (0,0) -- (2,0);
            \draw[\latticecolor, \latticethickness] (0,1) -- (2,1);
            \draw[\latticecolor, \latticethickness] (1,0) -- (1,2);
            \draw[good_red, line width = \supportthickness] (0,1) -- (2,1);
            \draw[good_red, line width = \supportthickness] (1,0) -- (1,2);
            \draw[fill=good_red, color = good_red] (0,0) circle (0.15);
            \foreach \ax/\ay in {0.5/1, 1.5/1, 1/0.5, 1/1.5}
                {\draw[shiftarw] (\ax-0.12,\ay-0.12) -- (\ax-0.42,\ay-0.42);}
        \end{scope}
        \begin{scope}[xshift=16cm]
            \draw[\latticecolor, \latticethickness] (0,2) -- (0,0) -- (2,0);
            \draw[\latticecolor, \latticethickness] (0,1) -- (2,1);
            \draw[\latticecolor, \latticethickness] (1,0) -- (1,2);
            \draw[good_blue, line width = \supportthickness] (0,0) -- (0,1) -- (1,1) -- (1,0) -- cycle;
            \draw[fill=good_blue, color = good_blue] (0,0) circle (0.15);
        \end{scope}
    \end{tikzpicture}
\end{equation*}

In the special case that $\delta = (0,0)$, the $X$- and $Z$-tiles are identical. Note that even then a tile code constructed from the stabilizer tiles is not self-dual in the conventional sense, as on the boundary there are only $X$ or only $Z$-stabilizers. An example of this is the following code, which belongs to the family of barbell codes, which are tile codes that can be realized on the barbell architecture~\cite{choe2026barbellcodesqldpccodes}:

\begin{equation}\label{eq: barbellw10tiles}
    \begin{tikzpicture}[scale=0.4, baseline=(current bounding box.center)]
        \def\bbhorizontal{{(0,1)},{(3,0)},{(3,1)},{(1,3)},{(2,3)}}
        \def\bbvertical{{(1,0)},{(2,0)},{(0,2)},{(0,3)},{(3,2)}}
        \def\bbgrid{%
            \foreach \tgx in {0,1,2,3} {\draw[\latticecolor,\latticethickness] (\tgx,0) -- (\tgx,4);}%
            \foreach \tgy in {0,1,2,3} {\draw[\latticecolor,\latticethickness] (0,\tgy) -- (4,\tgy);}}
        \begin{scope}[xshift=0cm]
            \bbgrid
            \foreach \tp in \bbhorizontal {\draw[good_red, line width=\supportthickness] \tp -- ++(1,0);}
            \foreach \tp in \bbvertical   {\draw[good_red, line width=\supportthickness] \tp -- ++(0,1);}
            \draw[fill=good_red, color = good_red] (0,0) circle (0.15);
        \end{scope}
        \begin{scope}[xshift=6cm]
            \bbgrid
            \foreach \tp in \bbhorizontal {\draw[good_blue, line width=\supportthickness] \tp -- ++(1,0);}
            \foreach \tp in \bbvertical   {\draw[good_blue, line width=\supportthickness] \tp -- ++(0,1);}
            \draw[fill=good_blue, color = good_blue] (0,0) circle (0.15);
        \end{scope}
    \end{tikzpicture}
\end{equation}

Moreover, all directional stabilizer tiles presented in~\cite{gu2026nearestneighbourgatesneedhighrate} are semi-self-dual by construction. In summary, most tile codes for which concrete ways of implementing them on superconducting hardware have been proposed are actually semi-self-dual.

It is useful to associate \textit{anchors} with the stabilizer tiles. For a semi-self-dual code with offset $\delta$, we put the anchor for an $X$-check at the vertex $v$ where it sits. For the $Z$-check, however, we put its anchor at $v + \delta$. For non-integer $\delta$, the anchor for a $Z$-check sits in a plaquette of the lattice, not at a vertex. For our example, the stabilizer tiles with their anchors (black circles with red/blue filling) and the corresponding tile code can look like this.

\begin{equation*}\label{eq: anchors}
    \begin{tikzpicture}[scale=0.4]
        \def\horizontalqubits{(0,2),(1,1)}
        \def\verticalqubits{(0,0),(0,1),(1,1),(2,1),(2,2)}

        \def\horizontalqubitsz{(\boxsize - 1 - 0,\boxsize - 1 - 2),(\boxsize - 1 - 1,\boxsize - 1 - 2),(\boxsize - 1 - 2,\boxsize - 1 - 0)}
        \def\verticalqubitsz{(\boxsize - 1 - 0,\boxsize - 1 - 0),(\boxsize - 1 - 2,\boxsize - 1 - 1),(\boxsize - 1 - 2,\boxsize - 1 - 2)}
        \def\boxsize{3}

        \begin{scope}[xshift=0cm]
            \draw[\latticecolor, \latticethickness] (3,0) -- (0,0) -- (0,3) ;
            \draw[\latticecolor, \latticethickness] (1,0) -- (1,3);
            \draw[\latticecolor, \latticethickness] (2,0) -- (2,3);
            \draw[\latticecolor, \latticethickness] (0,1) -- (3,1);
            \draw[\latticecolor, \latticethickness] (0,2) -- (3,2);
            \fill[color = good_red, opacity = .0] (0,0) -- (3,0) -- (3,3) -- (0,3) -- cycle;
            \foreach \pos in \horizontalqubits {
                \draw[good_red, line width = \supportthickness] \pos -- ++(1,0);
            }
            \foreach \pos in \verticalqubits {
                \draw[good_red, line width = \supportthickness] \pos -- ++(0,1);
            }

            \draw[fill=good_red] (0,0) circle (0.2);
        \end{scope}

        \def\horizontalqubitsz{(2,2),(2,1),(1,1), (0,1),(0,0)}
        \def\verticalqubitsz{(2,0) ,(1,1)}
        \begin{scope}[xshift=5cm]
            \draw[\latticecolor, \latticethickness] (3,0) -- (0,0) -- (0,3) ;
            \draw[\latticecolor, \latticethickness] (1,0) -- (1,3);
            \draw[\latticecolor, \latticethickness] (2,0) -- (2,3);
            \draw[\latticecolor, \latticethickness] (0,1) -- (3,1);
            \draw[\latticecolor, \latticethickness] (0,2) -- (3,2);

            \foreach \pos in \horizontalqubitsz {
                \draw[good_blue, line width = \supportthickness] \pos -- ++(1,0);
            }
            \foreach \pos in \verticalqubitsz {
                \draw[good_blue, line width = \supportthickness] \pos -- ++(0,1);
            }

            \draw[color = good_blue, thin] (.5,-.5) -- (.5,1.5) -- (1.5,1.5) -- (1.5,.5) -- (2.5,.5) -- (2.5,2.5) ;
            \draw[fill=good_blue] (.5,-.5) circle (0.2);
        \end{scope}
        \begin{scope}[xshift = 11cm, scale = 1.8]
            \foreach \x in {0,...,5} {
                \draw[\latticecolor, \latticethickness] (\x/2,0) -- (\x/2,2.5);
            }

            \foreach \y in {0,...,5} {
                \draw[\latticecolor, \latticethickness] (0,\y/2) -- (2.5,\y/2);
            }

            \foreach \x in {0,...,3} {
                \foreach \y in {0,...,3} {
                    \draw[fill=good_blue] (\x/2 + .25,\y/2 - .25) circle (0.1);
                }
            }

            \foreach \x in {0,...,3} {
                \foreach \y in {0,...,3} {
                    \draw[fill=good_red] (\x/2,\y/2) circle (0.1);
                }
            }

            \foreach \x in {0,...,3} {
                \draw[fill=good_red] (\x/2,-0.5) circle (0.1);
                \draw[fill=good_red] (\x/2,-1) circle (0.1);
                \draw[fill=good_red] (\x/2,2) circle (0.1);
            }

            \foreach \y in {0,...,3} {
                \draw[fill=good_blue] (-0.25,\y/2 - .25) circle (0.1);
                \draw[fill=good_blue] (-.75,\y/2 - .25) circle (0.1);
                \draw[fill=good_blue] (2.25,\y/2 - .25) circle (0.1);
            }
        \end{scope}
    \end{tikzpicture}
\end{equation*}
\textit{A Hadamard gate for tile codes.---} We now describe our protocol for implementing a Hadamard gate that works for any semi-self-dual tile code. This protocol is inspired by the surface code protocol as presented, for example, in \cite{HorsmanSurgery, Litinski_2019, Geher2024errorcorrected, Bombin_2009}. We visualize the protocol in \Cref{fig:main}. We proceed in two steps. We will first explain how one can fault-tolerantly implement a Hadamard gate with a byproduct of rotating a tile code patch. Then we explain how to rotate a tile code patch in a fault-tolerant manner. In total, this enables us to implement a Hadamard gate on a semi-self-dual tile code.

For the first step, we apply a transversal Hadamard gate to all physical qubits, which exchanges $X$-checks with $Z$-checks of the same support, and vice versa. This creates a tile code in which, for every $X$-check of the initial code, there is a $Z$-check at the same anchor, and vice versa. In case that $\delta$ is non-integer, this is a code with stabilizer tiles different from those of the initial code. However, by performing a sequence of two transversal SWAP layers, in which all data qubits swap roles with the check qubit to their left, and then with the check qubit below, we end up again in a tile code with the same stabilizer tile convention, see \Cref{fig:main} (b) and (c).
The resulting code now has exchanged $X$- and $Z$-boundaries. We fix this by a fault-tolerant rotation of the boundary, see \Cref{fig:main}(d).
First, we prepare physical qubits in $|0\rangle$ to the right of the code, as indicated by the dashed square in \Cref{fig:main}(d). Then we measure the stabilizers of an extended version of the code in which we let the $X$-boundary wrap around the bottom-right corner. After doing this a sufficient number of rounds (see \Cref{tab:rounds}), we measure with a modified version of the boundaries depicted in the next panel of \Cref{fig:main}(d). Again, we do this a sufficient number of rounds and then measure out the physical qubits on the left half in the $X$-basis. In conclusion, this yields a rotated tile code that has been shifted to the right. Using the moving protocol from~\cite{breuckmann2025logicaloperatorsderivedautomorphisms}, we can finally move the patch back to its initial position, as shown in \Cref{fig:main}.

\begin{figure*}[t]
  \centering
  \includegraphics[width=\textwidth]{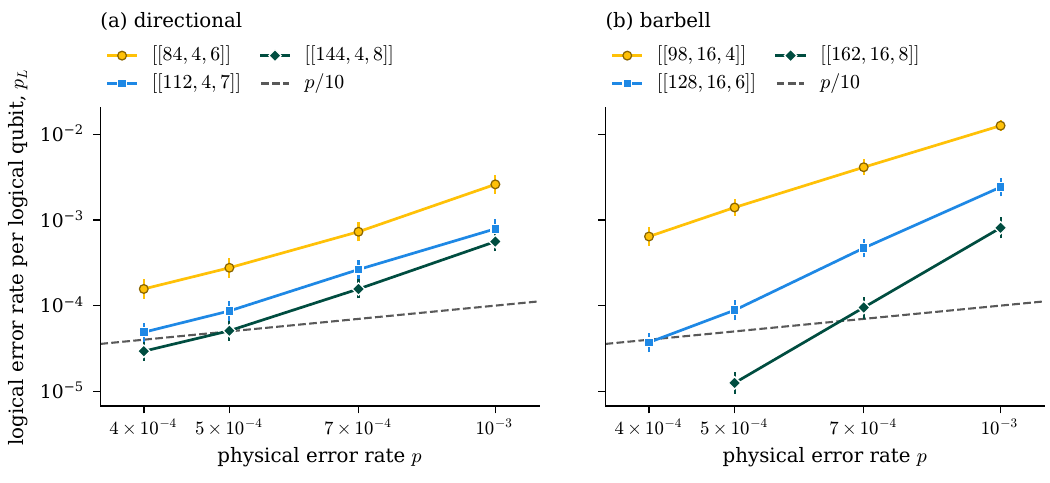}
  \caption{%
    Logical Hadamard error rate per logical qubit, $p_L = 1-(1-P_X-P_Z)^{1/k}$, as a function of the
    physical error rate $p$ of the SI1000 noise model, for (a) directional tile codes with weight-7 tiles
    ($k=4$; two-qubit gate error $p$) and (b) barbell codes with weight-10 tiles ($k=16$; two-qubit gate
    error $2p$). Stabilizer tiles are shown in \Cref{eq: directional_stabilizer_tiles} and
    \Cref{eq: barbellw10tiles}. $P_X$ and $P_Z$ are the fractions of shots in which at least one of the
    $k$ logical observables is flipped, for input states in the $X$- and $Z$-basis. The dashed line is the
    physical single-qubit gate error $p/10$; points below it fail less often than $k$ physical Hadamard
    gates applied in parallel. Error bars: 95\% intervals (see Table~\ref{tab:main_ler}).}\label{fig:hadamard_ler}
\end{figure*}

In \Cref{fig:main}, we also track a logical operator through the process, along with the associated anyons it moves. The logical action of this protocol depends on the swapping operations that we apply to bring the tile code from the dual lattice back to the primal lattice. In our case, we choose to swap data qubits to the left and then to the bottom. In this way, the action can be nicely described in terms of anyons. A logical $Z$-operator can be uniquely specified by the $X$-anyons that it carries from one side of the code to the other (the red circles in \Cref{fig:main}(b) describe the anyons in terms of anchors). Note that applying the transversal Hadamard gate and the shift yields a $Z$-anyon (blue circles), which is described by the same pattern (in terms of anchors) but shifted to the bottom-left by a half-step. We also track the anyons through the rotation protocol in \Cref{fig:main} (d): Both rotating and moving the patch modify the logical operator, but the anyon it is associated with stays the same. In that way, we can see that the logical action of the whole protocol is mapping a logical $Z$-operator associated with a certain $X$-anyon to the $X$-operator associated with the $Z$-anyon that has the same pattern shifted half a step to the bottom-left. In \Cref{app:worked}, we show a detailed, microscopic version of the protocol. In \Cref{app:classification}, we show that this always induces a logical Hadamard gate on all logical qubits followed by a circuit of CNOT gates.

Note that we could have decided to swap differently to turn the dual lattice into the primal lattice (top-right, bottom-right, top-left). This induces the same gate up to a so-called derived automorphism~\cite{breuckmann2025logicaloperatorsderivedautomorphisms}.

\textit{Circuit-level simulations.---} We simulated our protocol at the circuit level under the SI1000 noise model~\cite{gidney2021honeycomb,gidney2023yokedsurfacecodes} on directional tile codes and barbell codes with stabilizer tiles of weight 7 and 10, see \Cref{fig:hadamard_ler}.
The data in~\Cref{fig:hadamard_ler} shows that the logical Hadamard outperforms the physical Hadamard for a directional code of distance 8 for physical error rates below $5.0 \times 10^{-4}$ and a barbell code of distance 8 at physical error rates below $6.6 \times 10^{-4}$. This is remarkable for two reasons: For one, our protocol includes noisy encoding before and noisy measurement after the Hadamard protocol. Moreover, in the SI1000 noise model, single-qubit gates suffer from depolarizing noise of strength $p/10$ only. Despite both of these factors working against our protocol, our protocol outperforms the physical gate at moderate distances and physical error rates.
For more details on the simulation data, see \Cref{app:simulation}.

\textit{Summary.---} In this letter, we for the first time introduce a logical, fault-tolerant Hadamard gate for tile codes. Before this work, only pure $X$- and $Z$-type logical Pauli measurements and CNOT gates were implementable natively on tile codes. Our protocol applies to the large family of semi-self-dual tile codes, which includes, for example, all directional tile codes.

We believe this letter highlights the key selling point of tile codes: as with CNOT gates presented in~\cite{yang2025planarfaulttolerantquantumcomputation}, applying a Hadamard gate to a tile code imposes no additional connectivity constraints. In particular, for directional tile codes, the Hadamard gate can be realized on a nearest-neighbor chip.

\textit{Data availability.---} The Stim circuits of all data points in \Cref{fig:hadamard_ler} and \Cref{tab:main_ler} are available on Zenodo at \url{https://doi.org/10.5281/zenodo.25594327}.

\textit{Acknowledgments.---} We thank Pedro Parrado, Thomas Jerkovitz, Julien Drouet, Francisco Revson Fernandes Pereira, Fedor \v{S}imkovic, Sourav Majumder and Jernej Rudi Fin\v{z}gar for many insightful discussions.

\textit{AI statement.---} We came up with the protocol, its fault tolerance and logical action without AI. We then used AI to help generate the graphics in this document, the explicit microscopic examples in the appendix, and to assist with the numerical circuit-level simulations. In particular, because it was not open-source, we used Claude Opus 5.5~\cite{anthropic2026claudeopus55} to re-implement the VibeLSD decoder~\cite{koutsioumpas2025colourcodesreachsurface}.

\vspace{1cm}

\bibliographystyle{apsrev4-2}
\bibliography{refs}

\clearpage

\appendix
\setcounter{secnumdepth}{3}
\crefname{section}{Appendix}{Appendices}
\Crefname{section}{Appendix}{Appendices}

\section{Macroscopic language for tile codes}\label[appendix]{app: macrolanguage}

Here, we explain the macroscopic pictures of tile codes in more depth. In general, a box stands for the bulk region of a stabilizer. Red and blue lines mark the $B-1$ rows/columns of boundary stabilizers. The concrete microscopic version of a macroscopic picture, however, depends on the stabilizer tile. The picture

\begin{equation*}
    \begin{tikzpicture}
        \draw[] (0,0) rectangle (1.5,1.5);
        \draw[color = good_red, line width = .09cm, rounded corners] (0,-.2) -- (1.5,-.2);
        \draw[color = good_red, line width = .09cm, rounded corners] (0,1.7) -- (1.5,1.7);
        \draw[color = good_blue, line width = .09cm, rounded corners] (-.2,0) -- (-.2,1.5);
        \draw[color = good_blue, line width = .09cm, rounded corners] (1.7,0) -- (1.7,1.5);
    \end{tikzpicture}
\end{equation*}

\noindent depicts the tile code constructed from the standard recipe, that is, starting with some square layout of bulk stabilizers, adding the union of $B\times B$ boxes as qubit layout, adding $B-1$ columns (rows) of $Z$-type boundary stabilizers ($X$-type boundary stabilizers) on the left and right (top and bottom), removing unnecessary qubits and stabilizers and adding corner terms when possible. For different tiles, this can lead to different layouts. In the generic case, the construction finishes after adding the boundary stabilizers. As an example, for the stabilizer tiles

\begin{equation}\label{app_eq: vanilla_stabilizer_tiles}
    \begin{tikzpicture}[scale=0.4]
        \def\horizontalqubits{(0,0),(2,1),(2,2)}
        \def\verticalqubits{(0,2),(1,2),(2,0)}

        \def\horizontalqubitsz{(\boxsize - 1 - 0,\boxsize - 1 - 2),(\boxsize - 1 - 1,\boxsize - 1 - 2),(\boxsize - 1 - 2,\boxsize - 1 - 0)}
        \def\verticalqubitsz{(\boxsize - 1 - 0,\boxsize - 1 - 0),(\boxsize - 1 - 2,\boxsize - 1 - 1),(\boxsize - 1 - 2,\boxsize - 1 - 2)}
        \def\boxsize{3}

        \begin{scope}[xshift=0cm]
            \draw[\latticecolor, \latticethickness] (3,0) -- (0,0) -- (0,3) ;
            \draw[\latticecolor, \latticethickness] (1,0) -- (1,3);
            \draw[\latticecolor, \latticethickness] (2,0) -- (2,3);
            \draw[\latticecolor, \latticethickness] (0,1) -- (3,1);
            \draw[\latticecolor, \latticethickness] (0,2) -- (3,2);
            \fill[color = good_red, opacity = .0] (0,0) -- (3,0) -- (3,3) -- (0,3) -- cycle;
            \foreach \pos in \horizontalqubits {
                \draw[good_red, line width = \supportthickness] \pos -- ++(1,0);
            }
            \foreach \pos in \verticalqubits {
                \draw[good_red, line width = \supportthickness] \pos -- ++(0,1);
            }

            \draw[fill=good_red, color = good_red] (0,0) circle (0.15);
        \end{scope}

        \def\horizontalqubitsz{(0,2), (1,0), (2,0)}
        \def\verticalqubitsz{(0,0), (0,1), (2,2)}
        \begin{scope}[xshift=5cm]
            \draw[\latticecolor, \latticethickness] (3,0) -- (0,0) -- (0,3) ;
            \draw[\latticecolor, \latticethickness] (1,0) -- (1,3);
            \draw[\latticecolor, \latticethickness] (2,0) -- (2,3);
            \draw[\latticecolor, \latticethickness] (0,1) -- (3,1);
            \draw[\latticecolor, \latticethickness] (0,2) -- (3,2);

            \foreach \pos in \horizontalqubitsz {
                \draw[good_blue, line width = \supportthickness] \pos -- ++(1,0);
            }
            \foreach \pos in \verticalqubitsz {
                \draw[good_blue, line width = \supportthickness] \pos -- ++(0,1);
            }

            \draw[fill=good_blue, color = good_blue] (0,0) circle (0.15);
        \end{scope}
    \end{tikzpicture}
\end{equation}

the layout looks as

\begin{equation*}
    \begin{tikzpicture}[scale = .6, baseline=(current bounding box.center)]
            \foreach \x in {0,...,5} {
                \draw[\latticecolor, \latticethickness] (\x/2,0) -- (\x/2,3);
            }

            \foreach \y in {0,...,5} {
                \draw[\latticecolor, \latticethickness] (0,\y/2) -- (3,\y/2);
            }

            \foreach \x in {0,...,3} {
                \foreach \y in {0,...,3} {
                    \draw[fill=black] (\x/2,\y/2) circle (0.1);
                }
            }

            \foreach \x in {0,...,3} {
                \draw[fill=good_red, color = good_red] (\x/2,-0.5) circle (0.1);
                \draw[fill=good_red, color = good_red] (\x/2,-1) circle (0.1);
                \draw[fill=good_red, color = good_red] (\x/2,2) circle (0.1);
                \draw[fill=good_red, color = good_red] (\x/2,2.5) circle (0.1);
            }

            \foreach \y in {0,...,3} {
                \draw[fill=good_blue, color = good_blue] (-0.5,\y/2) circle (0.1);
                \draw[fill=good_blue, color = good_blue] (-1,\y/2) circle (0.1);
                \draw[fill=good_blue, color = good_blue] (2,\y/2) circle (0.1);
                \draw[fill=good_blue, color = good_blue] (2.5,\y/2) circle (0.1);
            }
            \begin{scope}[xshift = 6cm]
                \foreach \x in {0,...,5} {
                \draw[\latticecolor, \latticethickness] (\x/2,0) -- (\x/2,3);
            }

            \foreach \y in {0,...,5} {
                \draw[\latticecolor, \latticethickness] (0,\y/2) -- (3,\y/2);
            }

            \foreach \x in {0,...,3} {
                \foreach \y in {0,...,3} {
                    \draw[fill=black] (\x/2,\y/2) circle (0.1);
                }
            }

            \foreach \x in {0,...,3} {
                \draw[fill=good_blue, color = good_blue] (\x/2,-0.5) circle (0.1);
                \draw[fill=good_red, color = good_blue] (\x/2,-1) circle (0.1);
                \draw[fill=good_blue, color = good_blue] (\x/2,2) circle (0.1);
                \draw[fill=good_blue, color = good_blue] (\x/2,2.5) circle (0.1);
            }

            \foreach \y in {0,...,3} {
                \draw[fill=good_red, color = good_red] (-0.5,\y/2) circle (0.1);
                \draw[fill=good_red, color = good_red] (-1,\y/2) circle (0.1);
                \draw[fill=good_red, color = good_red] (2,\y/2) circle (0.1);
                \draw[fill=good_red, color = good_red] (2.5,\y/2) circle (0.1);
            }
            \end{scope}
\end{tikzpicture}
\end{equation*}

depending on where we put which boundaries.

For other stabilizer tiles, however, the last steps can change the layout. For example, for the semi-self-dual directional tiles

\begin{equation}\label{app_eq: directional_stabilizer_tiles}
    \begin{tikzpicture}[scale=0.4]
        \def\horizontalqubits{(0,2),(1,1)}
        \def\verticalqubits{(0,0),(0,1),(1,1),(2,1),(2,2)}

        \def\horizontalqubitsz{(\boxsize - 1 - 0,\boxsize - 1 - 2),(\boxsize - 1 - 1,\boxsize - 1 - 2),(\boxsize - 1 - 2,\boxsize - 1 - 0)}
        \def\verticalqubitsz{(\boxsize - 1 - 0,\boxsize - 1 - 0),(\boxsize - 1 - 2,\boxsize - 1 - 1),(\boxsize - 1 - 2,\boxsize - 1 - 2)}
        \def\boxsize{3}

        \begin{scope}[xshift=0cm]
            \draw[\latticecolor, \latticethickness] (3,0) -- (0,0) -- (0,3) ;
            \draw[\latticecolor, \latticethickness] (1,0) -- (1,3);
            \draw[\latticecolor, \latticethickness] (2,0) -- (2,3);
            \draw[\latticecolor, \latticethickness] (0,1) -- (3,1);
            \draw[\latticecolor, \latticethickness] (0,2) -- (3,2);
            \fill[color = good_red, opacity = .0] (0,0) -- (3,0) -- (3,3) -- (0,3) -- cycle;
            \foreach \pos in \horizontalqubits {
                \draw[good_red, line width = \supportthickness] \pos -- ++(1,0);
            }
            \foreach \pos in \verticalqubits {
                \draw[good_red, line width = \supportthickness] \pos -- ++(0,1);
            }

            \draw[fill=good_red, color = good_red] (0,0) circle (0.15);
        \end{scope}

        \def\horizontalqubitsz{(2,2),(2,1),(1,1), (0,1),(0,0)}
        \def\verticalqubitsz{(2,0) ,(1,1)}
        \begin{scope}[xshift=5cm]
            \draw[\latticecolor, \latticethickness] (3,0) -- (0,0) -- (0,3) ;
            \draw[\latticecolor, \latticethickness] (1,0) -- (1,3);
            \draw[\latticecolor, \latticethickness] (2,0) -- (2,3);
            \draw[\latticecolor, \latticethickness] (0,1) -- (3,1);
            \draw[\latticecolor, \latticethickness] (0,2) -- (3,2);

            \foreach \pos in \horizontalqubitsz {
                \draw[good_blue, line width = \supportthickness] \pos -- ++(1,0);
            }
            \foreach \pos in \verticalqubitsz {
                \draw[good_blue, line width = \supportthickness] \pos -- ++(0,1);
            }

            \draw[fill=good_blue, color = good_blue] (0,0) circle (0.15);
        \end{scope}
    \end{tikzpicture}
\end{equation}

the layouts would look as

\begin{equation*}\label{app_eq: layoutdire}
    \begin{tikzpicture}[scale = .6, baseline=(current bounding box.center)]
            \foreach \x in {0,...,5} {
                \draw[\latticecolor, \latticethickness] (\x/2,0) -- (\x/2,2.5);
            }

            \foreach \y in {0,...,5} {
                \draw[\latticecolor, \latticethickness] (0,\y/2) -- (2.5,\y/2);
            }

            \foreach \x in {0,...,3} {
                \foreach \y in {0,...,3} {
                    \draw[fill=black] (\x/2,\y/2) circle (0.1);
                }
            }

            \foreach \x in {0,...,3} {
                \draw[fill=good_red, color = good_red] (\x/2,-0.5) circle (0.1);
                \draw[fill=good_red, color = good_red] (\x/2,-1) circle (0.1);
                \draw[fill=good_red, color = good_red] (\x/2,2) circle (0.1);
            }

            \foreach \y in {0,...,3} {
                \draw[fill=good_blue, color = good_blue] (-0.5,\y/2) circle (0.1);
                \draw[fill=good_blue, color = good_blue] (-1,\y/2) circle (0.1);
                \draw[fill=good_blue, color = good_blue] (2,\y/2) circle (0.1);
            }
            \begin{scope}[xshift = 6cm]
                \foreach \x in {1,...,5} {
                \draw[\latticecolor, \latticethickness] (\x/2,0) -- (\x/2,3);
            }

            \foreach \y in {1,...,5} {
                \draw[\latticecolor, \latticethickness] (0,\y/2) -- (3,\y/2);
            }

            \foreach \x in {0,...,3} {
                \foreach \y in {0,...,3} {
                    \draw[fill=black] (\x/2,\y/2) circle (0.1);
                }
            }

            \foreach \x in {0,...,3} {
                \draw[fill=good_blue, color = good_blue] (\x/2,-0.5) circle (0.1);

                \draw[fill=good_blue, color = good_blue] (\x/2,2) circle (0.1);
                \draw[fill=good_blue, color = good_blue] (\x/2,2.5) circle (0.1);
            }

            \foreach \y in {0,...,3} {
                \draw[fill=good_red, color = good_red] (-0.5,\y/2) circle (0.1);
                \draw[fill=good_red, color = good_red] (2,\y/2) circle (0.1);
                \draw[fill=good_red, color = good_red] (2.5,\y/2) circle (0.1);
            }
            \end{scope}
\end{tikzpicture}
\end{equation*}

We also showed rectangular layouts with the boundary wrapping around the corners in \Cref{fig:main}. When both $X$- and $Z$-boundaries are on one side of the code, as in

\begin{equation*}
    \begin{tikzpicture}
  \draw[black!65,line width=0.5pt] (0,0) rectangle ++(3.2,1.5);
  \draw[bar,Zc] (-0.11,-0.11) -- ++(0,1.4);
  \draw[bar,Xc] (3.31,0.05) -- ++(0,1.4);
  \draw[bar,Zc] (-0.11,-0.11) -- ++(3.10,0);
  \draw[bar,Xc] (0.05,1.61) -- ++(1.30,0);
  \draw[bar,Zc] (1.65,1.61) -- ++(1.50,0);
    \end{tikzpicture}
\end{equation*}

we leave a $(B-1) \times (B-1)$ region of boundary stabilizers between the $X$ and the $Z$-boundary unoccupied in the third step of the construction:

\begin{equation*}
    \begin{tikzpicture}[scale = .6, baseline=(current bounding box.center)]
            \foreach \x in {0,...,11} {
                \draw[\latticecolor, \latticethickness] (\x/2,0) -- (\x/2,3);
            }

            \foreach \y in {0,...,5} {
                \draw[\latticecolor, \latticethickness] (0,\y/2) -- (6,\y/2);
            }

            \foreach \x in {0,...,9} {
                \foreach \y in {0,...,3} {
                    \draw[fill=black] (\x/2,\y/2) circle (0.1);
                }
            }

            \foreach \x in {0,...,3} {
                \draw[fill=good_red, color = good_red] (\x/2,2) circle (0.1);
                \draw[fill=good_red, color = good_red] (\x/2,2.5) circle (0.1);
            }
            \foreach \x in {-2,...,9} {
                \draw[fill=good_blue, color = good_blue] (\x/2,-.5) circle (0.1);
                \draw[fill=good_blue, color = good_blue] (\x/2,-1) circle (0.1);
            }

            \foreach \y in {0,...,3} {
                \draw[fill=good_red, color = good_red] (5,\y/2) circle (0.1);
                \draw[fill=good_red, color = good_red] (5.5,\y/2) circle (0.1);
            }

            \foreach \y in {0,...,3} {
                \draw[fill=good_blue, color = good_blue] (-0.5,\y/2) circle (0.1);
                \draw[fill=good_blue, color = good_blue] (-1,\y/2) circle (0.1);
            }
            \foreach \x in {6,...,9} {
                \draw[fill=good_blue, color = good_blue] (\x/2,2) circle (0.1);
                \draw[fill=good_blue, color = good_blue] (\x/2,2.5) circle (0.1);
            }
\end{tikzpicture}
\end{equation*}

In the generic case, again, this is the code. In the directional case, the last steps of the tile code construction for removing unused qubits and stabilizers would turn it into

\begin{equation*}
    \begin{tikzpicture}[scale = .6, baseline=(current bounding box.center)]
            \foreach \x in {0,...,6} {
                \draw[\latticecolor, \latticethickness] (\x/2,0) -- (\x/2,2.5);
            }
            \foreach \x in {7,...,11} {
                \draw[\latticecolor, \latticethickness] (\x/2,0) -- (\x/2,3);
            }

            \foreach \y in {2,...,5} {
                \draw[\latticecolor, \latticethickness] (0,\y/2) -- (6,\y/2);
            }
            \foreach \y in {1} {
                \draw[\latticecolor, \latticethickness] (0.5,\y/2) -- (6,\y/2);
            }

            \foreach \x in {0,...,9} {
                \foreach \y in {0,...,3} {
                    \draw[fill=black] (\x/2,\y/2) circle (0.1);
                }
            }

            \foreach \x in {0,...,4} {
                \draw[fill=good_red, color = good_red] (\x/2,2) circle (0.1);
            }
            \foreach \x in {-1,...,9} {
                \draw[fill=good_blue, color = good_blue] (\x/2,-.5) circle (0.1);

            }

            \foreach \y in {0,...,3} {
                \draw[fill=good_red, color = good_red] (5,\y/2) circle (0.1);
                \draw[fill=good_red, color = good_red] (5.5,\y/2) circle (0.1);
            }

            \foreach \y in {0,...,3} {
                \draw[fill=good_blue, color = good_blue] (-0.5,\y/2) circle (0.1);
                \draw[fill=good_blue, color = good_blue] (-1,\y/2) circle (0.1);
            }
            \foreach \x in {6,...,9} {
                \draw[fill=good_blue, color = good_blue] (\x/2,2) circle (0.1);
                \draw[fill=good_blue, color = good_blue] (\x/2,2.5) circle (0.1);
            }
\end{tikzpicture}
\end{equation*}

The other codes used in \Cref{fig:main} are constructed similarly. As logical operators always carry anyons on omitted stabilizers from one boundary to another boundary of the same color, one can always ensure that such a code has large enough distance by having the boundaries and corner boxes far enough from each other.

\section{An example of the protocol in microscopic language}
\label[appendix]{app:worked}

We carry the protocol out for the code drawn in \Cref{fig:main} (b) and determine the logical action it implements.  Everything below is explicit $\mathbb F_2$ linear algebra
on the stabilizer group, and every statement has been checked by computer.

\textit{The code.---}%
We start with the tile code shown in \Cref{fig:main}(b): $\opX$-anchors on $\{1,\dots,7\} \times \{3,\dots,6\}$, $\opZ$-anchors on
$\{2.5, 3.5,\dots,5.5\}\times\{1.5,2.5,\dots,7.5\}$, carrying the tiles of \Cref{fig:main}(a), and the
qubits are the edges of the square-shaped lattice with dangling edges on four sides with vertices $\{3,\dots,7\} \times \{4,\dots,8\}$.
The result is a $\code{60,4,5}$ code.

\begin{figure*}[p]
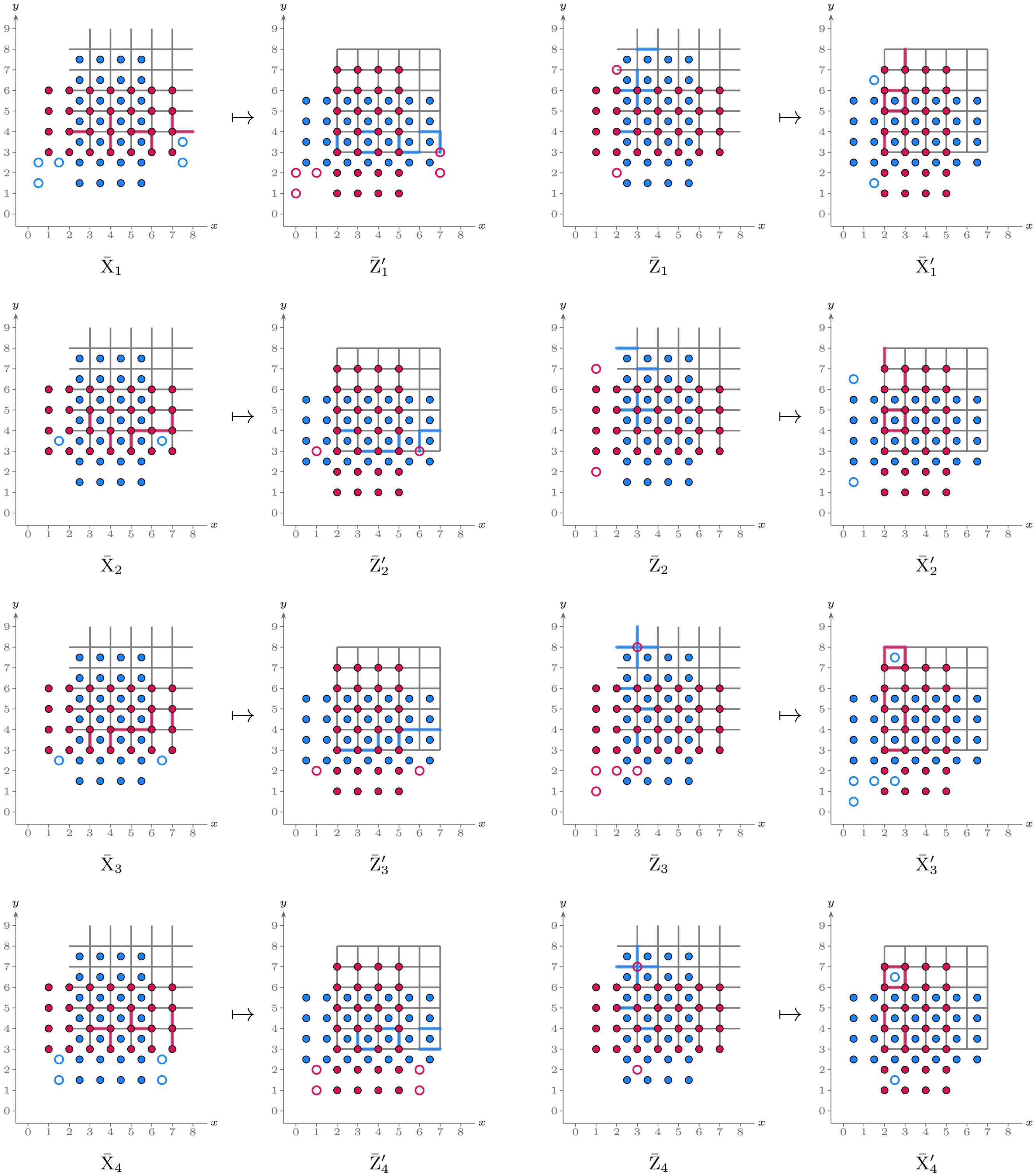

\centering
\definecolor{good_red}{RGB}{212,17,89}
\definecolor{good_blue}{RGB}{26,133,255}
\providecommand{\latticecolor}{gray}
\providecommand{\latticethickness}{thick}

\caption{\textbf{The four symplectic pairs $(\bar\opX_i,\bar\opZ_i)_{i=1}^4$ of logical Pauli operators, and their images after applying $H$ on all qubits and shifting them by $(-0.5,-0.5)$.} Row $i$ shows $\bar\opX_i\mapsto\bar\opZ_i'$ and $\bar\opZ_i\mapsto\bar\opX_i'$. Each panel shows the code with its full set of $\opX$ (red) and $\opZ$ (blue) stabilizer anchors; highlighted edges carry $\opX$ (red) or $\opZ$ (blue) Paulis, and open circles mark the anyons each operator carries, colored by the omitted stabilizer type. Under $H$ and the shift, each $\bar\opX_i$ ($\bar\opZ_i$) evolves into the product $\bar\opZ_i'$ ($\bar\opX_i'$) of $\opZ$ ($\opX$) Paulis, and the $(\bar\opX_i',\bar\opZ_i')_{i=1}^4$ again form four symplectic pairs.}
\label{fig:symplectic}\label{fig:symplectic-X}\label{fig:symplectic-Z}
\end{figure*}

\textit{Logical operators and their anyons.---}%
To describe the logical action of the protocol, we choose a symplectic basis of logical operators $(\bar{X}_i, \bar{Z}_i)_{i = 1}^4$ for the tile code described in \Cref{fig:symplectic}. The basis is chosen so that the supports of $\bar{X}_i$ and $\bar{Z}_i$ intersect in exactly one qubit $q_i$, with
\begin{align*}
    q_1=h_{2,4}, \\
    q_2 = v_{3,4}, \\
    q_3 = v_{3,3}, \\
    q_4 = h_{3,4},
\end{align*}
where $h_{a,b}$ and $v_{a,b}$ are the qubits on the horizontal and the vertical edge $\{(a,b), (a+1,b)\}$ and $\{(a,b), (a,b+1)\}$, respectively.
A logical $\opZ$-operator commutes with every $\opX$-check of the code, but it
anticommutes with $\opX$-tiles of the infinite plane sitting at positions that the
construction leaves out.  That set of positions is the anyon the operator transports,
and it is all we shall need; we draw it as open circles on the anchor positions. For example, we observe that $\bar{Z}_1$ and $\bar{X}_1$ transport the anyons $\{(2,2)\}$ and $\{(0.5, 1.5), (0.5, 2.5), (1.5, 2.5)\}$ to the anyons $\{(2,7)\}$ and $\{(7.5, 2.5), (7.5, 3.5)\}$, respectively.

\textit{Action of transversal Hadamard gates followed by shifting.--- } Our protocol starts with applying Hadamard on all data qubits, see \Cref{fig:symplectic}.
Then, we shift all qubits by $-0.5$ in both $x$- and $y$-direction.
As a result, qubits at the edges $h_{i,j}$ and $v_{i,j}$ are moved to $v_{i, j-1}$ and $h_{i-1, j}$, and the edges of data qubits form a square with smooth boundaries.
With these two steps, the original tile code, where the $\opX$ (and $\opZ$) boundaries are on the left and right (top and bottom) sides, becomes another tile code with different boundary types. This is because we chose our stabilizer tiles to be semi-self-dual. We will call this the dual of the original tile code, or simply the dual tile code.
Note that the transversal Hadamard also changes the type of physical Pauli from $\opX$ to $\opZ$, and vice versa, that logical operators are composed of.
We denote by $(\bar{Z}'_i, \bar{X}_i')_{i=1}^4$ the Pauli operators which $(\bar{X}_i, \bar{Z}_i)_{i=1}^4$ are mapped to, i.e.,
\begin{align}\label{eq:XandZmapsto}
\begin{aligned}
    \bar{\opX}_i \mapsto \bar{\opZ}'_i, \quad \bar{\opZ}_i \mapsto \bar{\opX}'_i.
\end{aligned}
\end{align}
It is clear that $(\bar{Z}'_i, \bar{X}_i')_{i=1}^4$ form a symplectic basis for the dual tile code. Anyons characterizing the original tile code's logical operators are also transformed as stabilizers are.

\begin{figure*}[t]
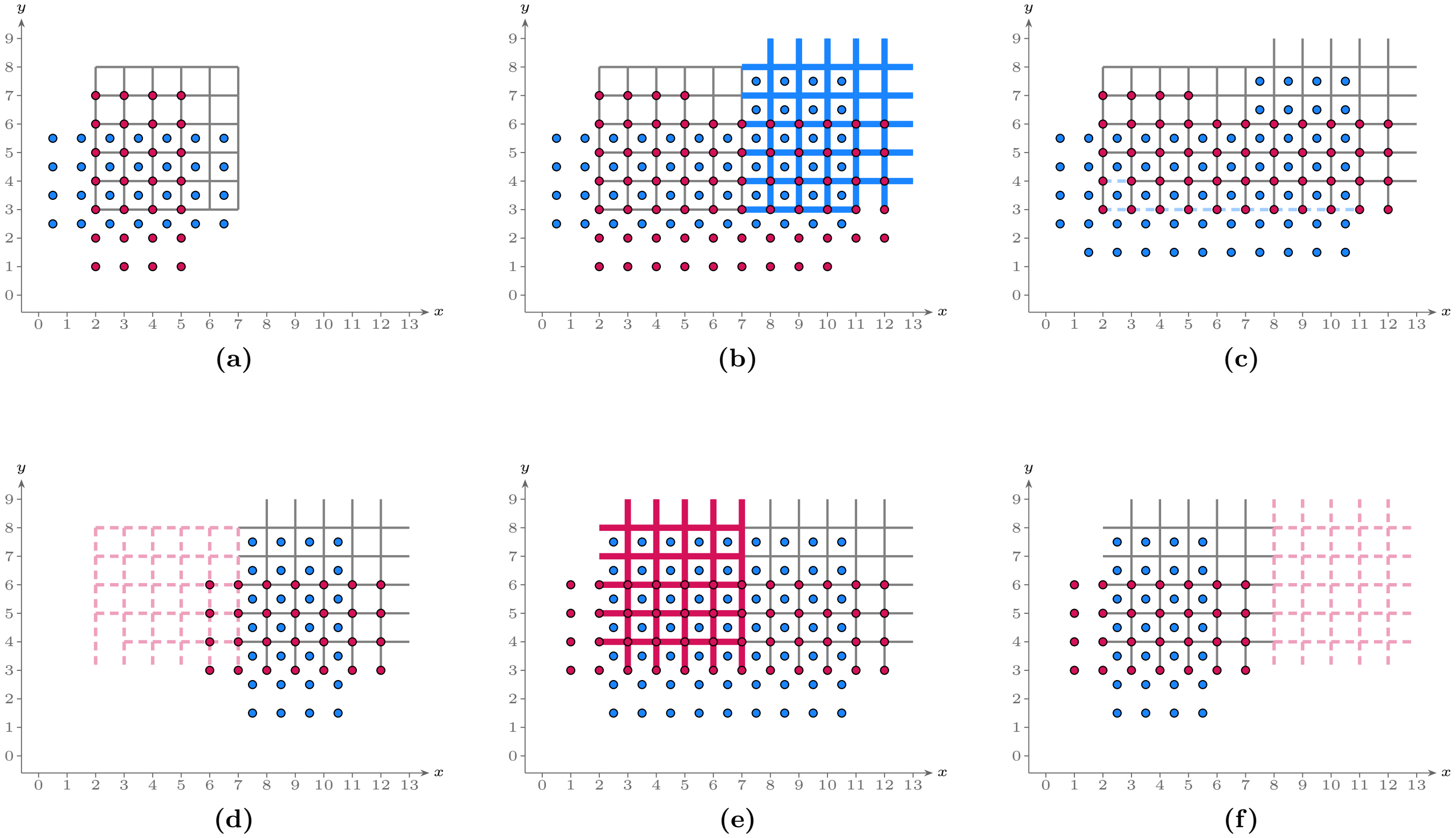

\centering
\definecolor{good_red}{RGB}{212,17,89}
\definecolor{good_blue}{RGB}{26,133,255}
\providecommand{\latticecolor}{gray}
\providecommand{\latticethickness}{thin}

\caption{\textbf{Appearing and disappearing qubits across the rotation protocol (Steps 1--6).} Gray edges are unchanged qubits.
\textbf{(a)}~Step~1: the code after the transversal $H$ and the shift, with $\opX$-check boundaries at the top and bottom and $\opZ$-check boundaries on the left and right.
\textbf{(b)}~Step~2: bold solid blue marks the qubits newly reset in the $\opZ$-basis.
\textbf{(c)}~Step~3: faded dashed blue marks the ten qubits measured out in the $\opZ$-basis at the indicated positions.
\textbf{(d)}~Step~4: faded dashed red marks the Step~3 qubits (with midpoint $x\le 7$) that are measured out in the $\opX$-basis.
\textbf{(e)}~Step~5: bold solid red marks the qubits newly reset in the $\opX$-basis, shown together with both lattices merged.
\textbf{(f)}~Step~6: faded dashed red marks the Step~5 qubits that are measured out in the $\opX$-basis.}
\label{fig:rotation-steps}
\end{figure*}

\textit{Action of the rotation step.--- } We perform a sequence of tile code deformations to rotate the boundaries of $\opX$-checks on the top and the bottom (and $\opZ$-checks on the left and the right) by 90 degrees as follows, see \Cref{fig:rotation-steps}(a)--(f). Note that $d$ rounds of syndrome measurements in every step can be carried out for fault tolerance of the protocol against measurement errors.

We start with the tile code in Step 1 (\Cref{fig:rotation-steps}(a)). In Step 2 (\Cref{fig:rotation-steps}(b)), we first reset qubits in the $\opZ$-basis to extend the tile code. Note that one needs to reset enough qubits so that the desired rotated tile code fits into the region of reset qubits. We extend the boundary of $\opX$-checks to the bottom right, and then place the boundary of $\opZ$-checks at the top right.
In Step 3 (\Cref{fig:rotation-steps}(c)), we change the Pauli type of the boundary of $\opX$ at the bottom from $\opX$ to $\opZ$, and since some of the qubits are not in the support of any $\opX$-check anymore, we remove them from the code by measuring them in the $\opZ$-basis.
Note that by doing so, some $\opZ$-checks get truncated.
In Step 4 (\Cref{fig:rotation-steps}(d)), we measure the remaining qubits from the original code in the $\opX$-basis. Some of the $\opX$-checks get truncated to the new code lattice in this step.
The remaining steps are for translating the code lattice back to its original position, and they were already explained in \cite{breuckmann2025logicaloperatorsderivedautomorphisms}.
In Step 5 (\Cref{fig:rotation-steps}(e)), we extend the code to the left by a certain amount so that the new lattice includes all qubits that we need in the end. We first reset all new qubits in the $\opX$-basis, and put new stabilizers as we do in the usual tile code construction.
In Step 6 (\Cref{fig:rotation-steps}(f)), we measure out unnecessary qubits in the $\opX$-basis to finally obtain the desired code.

We track how the logical operators $(\bar{Z}'_i, \bar{X}'_i)$ and the anyons evolve from the sequence of code deformations.
We explain how $\bar{Z}'_i$ is deformed, see \Cref{fig:track-Z'}. The operator $\bar{\opZ}'_1$ of Step 1 is extended to the right so that the anyon at the bottom-right corner is transported to the top-right corner. In Step 3, we get the equivalent logical operator by multiplying one from Step 2 by some of the new boundary $\opZ$-checks at the bottom. Note that the boundary $\opZ$-stabilizers we are multiplying transport the anyon on the bottom-left corner to the bottom-right corner.
Step 4 does not affect the logical operator.
In Step 5, we get another equivalent logical operator in the extended code by multiplying some $\opZ$-checks.
We choose to place the equivalent logical operator on the left side of the code.
Note that the product of those $\opZ$-checks transports the anyons at the corners on the right to the left.
Step 6 does not affect the logical operator, and this is the result of the rotation protocol on $\bar{\opZ}'_i$.
We observed that $\bar{\opZ}_i'$ is mapped to some product of $\{\bar{\opZ}_j\}$. Explicitly, we have
\begin{align}
\begin{aligned}
    \bar{\opZ}'_1 &\mapsto \bar{\opZ}_1 \bar{\opZ}_4, \\
    \bar{\opZ}'_2 &\mapsto \bar{\opZ}_1, \\
    \bar{\opZ}'_3 &\mapsto \bar{\opZ}_2, \\
    \bar{\opZ}'_4 &\mapsto \bar{\opZ}_1 \bar{\opZ}_3\bar{\opZ}_4 \,.
\end{aligned}\label{eq:Z'mapsto}
\end{align}

Deformation of $\bar{X}'_i$ can be understood analogously, see \Cref{fig:track-X'}. We have
\begin{align}
    \begin{aligned}
    \bar{\opX}'_1 &\mapsto \bar{\opX}_3 \bar{\opX}_4, \\
    \bar{\opX}'_2 &\mapsto \bar{\opX}_1 \bar{\opX}_4, \\
    \bar{\opX}'_3 &\mapsto \bar{\opX}_2, \\
    \bar{\opX}'_4 &\mapsto \bar{\opX}_3\,.
    \end{aligned}\label{eq:X'mapsto}
\end{align}

\textit{Action of the whole protocol.--- } From \Cref{eq:Z'mapsto,eq:X'mapsto}, we see that the whole protocol implements a logical action
\begin{align}
\begin{aligned}
    \bar{\opX}_1 &\mapsto \bar{\opZ}_1 \bar{\opZ}_4, &\qquad
    \bar{\opZ}_1 &\mapsto \bar{\opX}_3 \bar{\opX}_4, \\
    \bar{\opX}_2 &\mapsto \bar{\opZ}_1, &\qquad
    \bar{\opZ}_2 &\mapsto \bar{\opX}_1 \bar{\opX}_4, \\
    \bar{\opX}_3 &\mapsto \bar{\opZ}_2, &\qquad
    \bar{\opZ}_3 &\mapsto \bar{\opX}_2, \\
    \bar{\opX}_4 &\mapsto \bar{\opZ}_1 \bar{\opZ}_3 \bar{\opZ}_4, &\qquad
    \bar{\opZ}_4 &\mapsto \bar{\opX}_3 \,.
\end{aligned}\label{eq:mapsto}
\end{align}
This is a logical Hadamard gate $H^{\otimes 4}$ followed by CNOT and SWAP gates, see \Cref{app:classification}.

\usetikzlibrary{arrows.meta}

\begin{figure*}[p]
\centering
\definecolor{good_red}{RGB}{212,17,89}
\definecolor{good_blue}{RGB}{26,133,255}
\scalebox{0.97}{%
%
}
\caption{Tracking the operators $\bar\opZ_i'$ of \Cref{fig:symplectic} through the rotation protocol. Colors and symbols are as in \Cref{fig:symplectic}. In Step~5, the tracked representative is multiplied by $\opZ$-stabilizers of the grown patch;
the resulting operator is the string representative with endpoints at the top-left and
bottom-left corners.}
\label{fig:track-Z'}
\end{figure*}
\begin{figure*}[p]
\centering
\definecolor{good_red}{RGB}{212,17,89}
\definecolor{good_blue}{RGB}{26,133,255}
\scalebox{0.97}{%
%
%
}
\caption{Tracking the operators $\bar\opX_i'$ of \Cref{fig:symplectic} through the rotation protocol. Colors and symbols are as in \Cref{fig:symplectic}.
In Step~2, the tracked representative is multiplied by $\opX$-stabilizers of the grown patch;
the resulting operator is the string representative with endpoints at the top-left and
bottom-right corners.}
\label{fig:track-X'}
\end{figure*}

\section{The byproduct is a CNOT circuit}
\label[appendix]{app:classification}

Conjugation with a logical Clifford operator $U$ acts on the logical Pauli operators as
\[
U\bar\opX_iU^\dagger\propto\prod_j\bar\opX_j^{A_{ij}}\bar\opZ_j^{B_{ij}},\qquad
U\bar\opZ_iU^\dagger\propto\prod_j\bar\opX_j^{C_{ij}}\bar\opZ_j^{D_{ij}}
\]
for a symplectic matrix $\left(\begin{smallmatrix}A&B\\ C&D\end{smallmatrix}\right)$ over
$\mathbb F_2$, which determines $U$ up to a Pauli operator and a phase~\cite{Dehaene_2003}.

Our protocol exchanges $\opX$- and $\opZ$-type operators exactly once, in the transversal
Hadamard gate. All other steps are SWAP gates and CSS code deformations, that is,
preparations and measurements of qubits in the $\opX$- or $\opZ$-basis and measurements of
$\opX$- and $\opZ$-type stabilizers. These keep the two types apart. Hence $A=D=0$, so the
protocol maps $\bar\opX_i$ to $\prod_j\bar\opZ_j^{B_{ij}}$ and $\bar\opZ_i$ to
$\prod_j\bar\opX_j^{C_{ij}}$, up to signs. Since the matrix is symplectic,
$C=B^{-T}$, the inverse transpose of $B$.

This is a Hadamard gate $H^{\otimes k}$ on all logical qubits followed by a CNOT circuit that acts via
\begin{align}
\bar\opZ_i\mapsto \prod_j\bar\opZ_j^{B_{ij}},\quad \bar\opX_i \mapsto
\prod_j\bar\opX_j^{C_{ij}} \,.
\end{align}
By Gaussian
elimination, we can write the matrix $B$ as a product of elementary matrices which correspond to CNOT and SWAP gates.

For the $\code{60,4,5}$ code of \Cref{app:worked}, \Cref{eq:mapsto} gives
\[
B=\begin{pmatrix}1&0&0&1\\ 1&0&0&0\\ 0&1&0&0\\ 1&0&1&1\end{pmatrix}
\]
which corresponds to the logical circuit
\[
U=\mathrm{SWAP}_{1,2}\mathrm{SWAP}_{1,3}\mathrm{SWAP}_{1,4}\mathrm{CNOT}_{2,1}
\mathrm{CNOT}_{1,4}H^{\otimes 4},
\]
where $\mathrm{CNOT}_{c,t}$ has control $c$ and target $t$, and the rightmost gate is applied first.

As CNOT and SWAP gates can be implemented on tile codes using the protocol from~\cite{yang2025planarfaulttolerantquantumcomputation}, this shows that our protocol enables a logical Hadamard gate for all semi-self-dual tile codes.

\section{Circuit-level noise simulations}
\label[appendix]{app:simulation}
\begin{table*}[t]
\caption{Number of syndrome-extraction rounds applied after each step of the Hadamard protocol (Steps as in \Cref{fig:rotation-steps}).
The data qubits are reset in the input basis and measured for $u$ rounds (prep.).
The transversal $H$ (with a shift for the directional code) then gives the Step~1 code, which is extended at once without further rounds.
Steps 2, 3 and 5 are followed by $D$ rounds and Steps 4 and 6 by $u$ rounds; a transversal readout in the conjugate basis follows Step~6.
Directional code: $u=2$, $D=2\lceil d/2\rceil$ (rounds come in pairs, the routing word followed by its inverse); barbell code: $u=1$, $D=d$.}
\label{tab:rounds}
\begin{ruledtabular}
\begin{tabular}{llcccccccc}
 & & & \multicolumn{6}{c}{Step} & \\
\cline{4-9}
code & $[[n,k,d]]$ & prep. & 1 & 2 & 3 & 4 & 5 & 6 & total \\
\colrule
directional & $[[84,4,6]]$  & 2 & 0 & 6 & 6 & 2 & 6 & 2 & 24 \\
            & $[[112,4,7]]$ & 2 & 0 & 8 & 8 & 2 & 8 & 2 & 30 \\
            & $[[144,4,8]]$ & 2 & 0 & 8 & 8 & 2 & 8 & 2 & 30 \\
\colrule
barbell     & $[[98,16,4]]$  & 1 & 0 & 4 & 4 & 1 & 4 & 1 & 15 \\
            & $[[128,16,6]]$ & 1 & 0 & 6 & 6 & 1 & 6 & 1 & 21 \\
            & $[[162,16,8]]$ & 1 & 0 & 8 & 8 & 1 & 8 & 1 & 27 \\
\end{tabular}
\end{ruledtabular}
\end{table*}

\begin{figure*}[t]
  \centering
  \includegraphics[width=\textwidth]{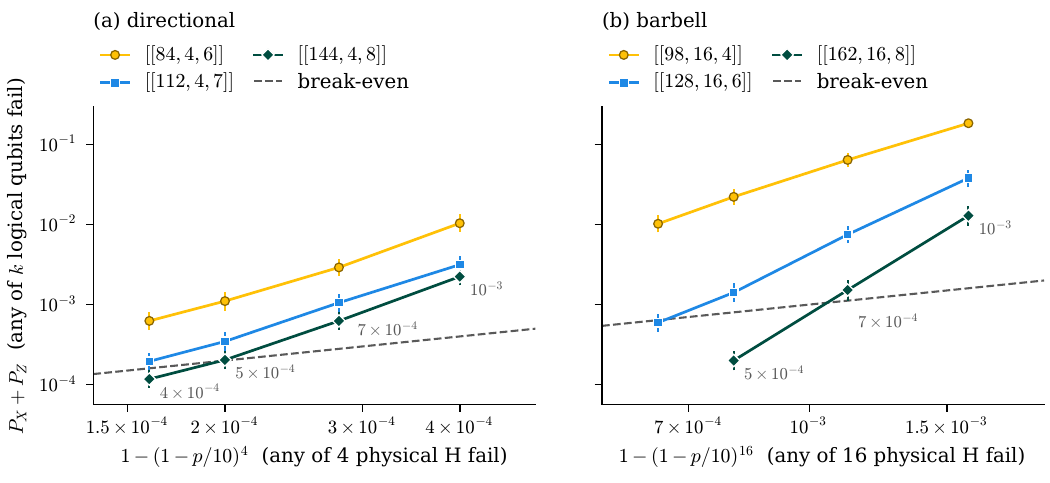}
  \caption{Probability that at least one of the $k$ logical qubits fails in one logical Hadamard,
  $P_X+P_Z$, against the probability that at least one of $k$ physical Hadamard gates with error $p/10$
  fails, $1-(1-p/10)^k$, for (a) the directional and (b) the barbell codes. Points below the dashed line
  beat break-even; labels on the $d=8$ points give the physical error rate $p$; the other points use the same $p$ values. SI1000 noise, with two-qubit gates at $2p$ for
  the barbell code; VibeLSD decoding. Error bars: 95\% intervals from Jeffreys posteriors (see
  Table~\ref{tab:main_ler}).}
  \label{fig:block_vs_physical}
\end{figure*}

\begin{table*}[t]
\caption{Data points of \Cref{fig:hadamard_ler,fig:block_vs_physical}. All circuits use SI1000 noise; for the barbell code every two-qubit gate has error $2p$ instead of $p$; decoding uses VibeLSD with 16 ensemble members, stopping once 4 members have converged. We list failed/total shots of the logical Hadamard protocol and $\bar{w}_X$ and $\bar{w}_Z$, the mean number of flipped logical observables (out of $k$) in a failed shot for input states in the $X$- and $Z$-basis. With $P_\sigma = f_\sigma/N_\sigma$ for $f_\sigma$ failures in $N_\sigma$ shots ($\sigma\in\{X,Z\}$), an upper bound on the block failure probability is $e = P_X + P_Z$ and the per-logical-qubit error rate is $p_L = 1-(1-e)^{1/k}$. For the 95\% interval we treat each failure probability as a random variable $\tilde{P}_\sigma \sim \mathrm{Beta}\bigl(f_\sigma+\tfrac12,\, N_\sigma-f_\sigma+\tfrac12\bigr)$, the posterior of the Jeffreys prior~\cite{Brown2001}, and take the 2.5--97.5\% range of $1-(1-\tilde{P}_X-\tilde{P}_Z)^{1/k}$ over independent samples of $\tilde{P}_X$ and $\tilde{P}_Z$. The last column compares $p_L$ with a physical single-qubit gate of error $p/10$; bold entries are below break-even even at the upper end of the 95\% interval.}
\label{tab:main_ler}
\footnotesize
\begin{ruledtabular}
\begin{tabular}{lcccccccccc}
code & $[[n,k,d]]$ & rounds & $p$ & $X$: failed/shots & $Z$: failed/shots & $\bar{w}_X$ & $\bar{w}_Z$
  & $e= P_X+P_Z$ & $p_L$ [95\% CI] & $p_L/(p/10)$ \\
\colrule
directional& $[[84,4,6]]$ & $24$ & $4\times10^{-4}$ & $30/144896$ & $30/71680$ & $2.3$ & $1.5$ & $6.3\times10^{-4}$ & $1.6\,[1.2,2.0]\times10^{-4}$ & $3.91$ \\
& & & $5\times10^{-4}$ & $30/95744$ & $30/37888$ & $2.3$ & $1.6$ & $1.1\times10^{-3}$ & $2.8\,[2.1,3.6]\times10^{-4}$ & $5.53$ \\
& & & $7\times10^{-4}$ & $30/23552$ & $31/18944$ & $2.4$ & $1.6$ & $2.9\times10^{-3}$ & $7.3\,[5.7,9.4]\times10^{-4}$ & $10.4$ \\
& & & $10^{-3}$ & $30/6656$ & $30/5120$ & $2.5$ & $1.8$ & $1.0\times10^{-2}$ & $2.6\,[2.0,3.4]\times10^{-3}$ & $26.0$ \\
\colrule
directional& $[[112,4,7]]$ & $30$ & $4\times10^{-4}$ & $30/392192$ & $30/251904$ & $3.3$ & $2.3$ & $2.0\times10^{-4}$ & $4.9\,[3.8,6.3]\times10^{-5}$ & $1.22$ \\
& & & $5\times10^{-4}$ & $30/257024$ & $30/130560$ & $3.3$ & $2.4$ & $3.5\times10^{-4}$ & $8.7\,[6.6,11]\times10^{-5}$ & $1.73$ \\
& & & $7\times10^{-4}$ & $30/70656$ & $30/47616$ & $3.1$ & $2.4$ & $1.1\times10^{-3}$ & $2.6\,[2.0,3.4]\times10^{-4}$ & $3.77$ \\
& & & $10^{-3}$ & $31/23552$ & $30/16384$ & $3.1$ & $2.2$ & $3.1\times10^{-3}$ & $7.9\,[6.1,10]\times10^{-4}$ & $7.88$ \\
\colrule
directional& $[[144,4,8]]$ & $30$ & $4\times10^{-4}$ & $30/611328$ & $30/438784$ & $2.7$ & $1.9$ & $1.2\times10^{-4}$ & $2.9\,[2.3,3.8]\times10^{-5}$ & $\mathbf{0.73}$ \\
& & & $5\times10^{-4}$ & $30/480768$ & $30/212480$ & $2.9$ & $2.1$ & $2.0\times10^{-4}$ & $5.1\,[3.9,6.7]\times10^{-5}$ & $1.02$ \\
& & & $7\times10^{-4}$ & $30/110080$ & $30/84992$ & $2.8$ & $1.8$ & $6.3\times10^{-4}$ & $1.6\,[1.2,2.0]\times10^{-4}$ & $2.23$ \\
& & & $10^{-3}$ & $30/31232$ & $30/23552$ & $2.8$ & $1.9$ & $2.2\times10^{-3}$ & $5.6\,[4.3,7.2]\times10^{-4}$ & $5.59$ \\
\colrule
barbell & $[[98,16,4]]$ & $15$ & $4\times10^{-4}$ & $34/8192$ & $31/5120$ & $6.8$ & $8.3$ & $1.0\times10^{-2}$ & $6.4\,[5.0,8.2]\times10^{-4}$ & $16.0$ \\
& & & $5\times10^{-4}$ & $38/3072$ & $30/3072$ & $6.9$ & $7.9$ & $2.2\times10^{-2}$ & $1.4\,[1.1,1.8]\times10^{-3}$ & $28.0$ \\
& & & $7\times10^{-4}$ & $57/2048$ & $37/1024$ & $7.1$ & $7.7$ & $6.4\times10^{-2}$ & $4.1\,[3.3,5.1]\times10^{-3}$ & $58.9$ \\
& & & $10^{-3}$ & $93/1024$ & $95/1024$ & $7.6$ & $7.7$ & $1.8\times10^{-1}$ & $1.3\,[1.1,1.5]\times10^{-2}$ & $126$ \\
\colrule
barbell & $[[128,16,6]]$ & $21$ & $4\times10^{-4}$ & $30/80384$ & $30/135168$ & $7.8$ & $7.0$ & $6.0\times10^{-4}$ & $3.7\,[2.9,4.8]\times10^{-5}$ & $0.93$ \\
& & & $5\times10^{-4}$ & $30/30720$ & $30/68608$ & $8.0$ & $7.3$ & $1.4\times10^{-3}$ & $8.8\,[6.8,12]\times10^{-5}$ & $1.77$ \\
& & & $7\times10^{-4}$ & $30/7680$ & $33/9216$ & $7.7$ & $7.5$ & $7.5\times10^{-3}$ & $4.7\,[3.7,6.0]\times10^{-4}$ & $6.71$ \\
& & & $10^{-3}$ & $35/1536$ & $31/2048$ & $7.8$ & $7.8$ & $3.8\times10^{-2}$ & $2.4\,[1.9,3.1]\times10^{-3}$ & $24.1$ \\
\colrule
barbell & $[[162,16,8]]$ & $27$ & $5\times10^{-4}$ & $30/196864$ & $30/626944$ & $7.4$ & $7.9$ & $2.0\times10^{-4}$ & $1.3\,[0.9,1.7]\times10^{-5}$ & $\mathbf{0.25}$ \\
& & & $7\times10^{-4}$ & $30/24576$ & $30/100608$ & $8.1$ & $7.4$ & $1.5\times10^{-3}$ & $9.5\,[7.1,13]\times10^{-5}$ & $1.36$ \\
& & & $10^{-3}$ & $30/3072$ & $31/9984$ & $7.6$ & $7.9$ & $1.3\times10^{-2}$ & $8.1\,[6.1,11]\times10^{-4}$ & $8.09$ \\
\end{tabular}
\end{ruledtabular}
\end{table*}

Our circuit-level simulations for~\Cref{fig:hadamard_ler} use Stim~\cite{gidney2021stim}.
Circuits are compiled into gates native to superconducting hardware: resets and measurements in the
$Z$-basis, single-qubit Clifford rotations (including $H$), and CZ gates for the barbell codes or iSWAP
gates for the directional codes. The directional circuits additionally use CZ gates only to realize the
two SWAP layers of the shift (a SWAP is one iSWAP and one CZ up to single-qubit gates).
We simulate the protocol end-to-end under the SI1000 noise model~\cite{gidney2021honeycomb,gidney2023yokedsurfacecodes}. For a physical error rate $p$, two-qubit gates are followed by two-qubit depolarizing noise of strength $p$, single-qubit gates and idling qubits by single-qubit depolarizing noise of strength $p/10$, resets prepare the wrong state with probability $2p$, measurement outcomes are flipped with probability $5p$, and qubits that idle during a measurement or reset suffer depolarizing noise of strength $2p$.
For the barbell codes, since two-qubit gates are available through central elements or near-local couplers, we assume in addition that two-qubit gates have noise strength $2p$ instead of $p$ as in the usual SI1000 noise model. To make the protocol fault-tolerant, we scale the number of syndrome-extraction rounds for certain steps with the code distance, see \Cref{tab:rounds}. We refer to \cite{gu2026nearestneighbourgatesneedhighrate,choe2026barbellcodesqldpccodes} for the details of the syndrome-extraction rounds of these codes.
We decode with VibeLSD~\cite{koutsioumpas2025colourcodesreachsurface}, an ensemble of 16 belief-propagation (BP) decoders~\cite{Gallager1963,Poulin2008} that stops once 4 members have converged, each running 60--120 iterations followed by localized-statistics decoding (LSD)~\cite{Hillmann2025}.
We decode with a sliding window~\cite{Dennis_2002,Skoric_2023,gong2024lowlatencyiterativedecodingqldpc}: each window spans $D$ rounds, with $D$ as in \Cref{tab:rounds}, and only corrections in its first $D/2$ rounds are committed before the window moves on.

For each data point in~\Cref{fig:hadamard_ler}, we collect at least 30 failure events for each experiment. For completeness, \Cref{fig:block_vs_physical} shows the data of \Cref{fig:hadamard_ler} without normalizing per logical qubit: it compares the probability that at least one of the $k$ logical qubits fails with the probability that at least one of $k$ physical Hadamard gates fails. \Cref{tab:main_ler} shows all data including how many of the observables are flipped per failed shot.

\end{document}